\documentclass[aps,prl,reprint,superscriptaddress,amsmath,amssymb]{revtex4-2}
\usepackage{graphicx}
\usepackage{bm}

\begin{document}

\title{Topological Reversals in Poynting-Vector Skyrmions Driven by Spin--Orbit Interaction}

\affiliation{State Key Laboratory of Precision Measurement Technology and
  Instruments, Department of Precision Instrument, Tsinghua University, Beijing
  100084, China}
\affiliation{State Key Laboratory of Integrated Optoelectronics,
    College of Electronic Science and Engineering, Jilin University,
    Changchun 130012, China}
\affiliation{Weiyang College, Tsinghua University, Beijing 100084, China}

\author{Xiao-Yi Shen}
\affiliation{State Key Laboratory of Precision Measurement Technology and
  Instruments, Department of Precision Instrument, Tsinghua University, Beijing
  100084, China}
\affiliation{Weiyang College, Tsinghua University, Beijing 100084, China}

\author{Zhen-Ze Li}
\email{zhenze_lee@163.com}
\affiliation{State Key Laboratory of Precision Measurement Technology and
  Instruments, Department of Precision Instrument, Tsinghua University, Beijing
  100084, China}

\author{Kun-Peng Chen}
\affiliation{State Key Laboratory of Precision Measurement Technology and
  Instruments, Department of Precision Instrument, Tsinghua University, Beijing
  100084, China}

\author{Zhan-Qi Qin}
\affiliation{State Key Laboratory of Integrated Optoelectronics,
    College of Electronic Science and Engineering, Jilin University,
    Changchun 130012, China}

\author{Wei Gong}
\affiliation{State Key Laboratory of Integrated Optoelectronics,
    College of Electronic Science and Engineering, Jilin University,
    Changchun 130012, China}

\author{Yuan~Liu}
\affiliation{State Key Laboratory of Precision Measurement Technology and
  Instruments, Department of Precision Instrument, Tsinghua University, Beijing
  100084, China}

\author{Pei-jin Wu}
\affiliation{State Key Laboratory of Precision Measurement Technology and
  Instruments, Department of Precision Instrument, Tsinghua University, Beijing
  100084, China}

\author{Peng-Yi Feng}
\affiliation{State Key Laboratory of Precision Measurement Technology and
  Instruments, Department of Precision Instrument, Tsinghua University, Beijing
  100084, China}

\author{Shu-Lang Lin}
\affiliation{State Key Laboratory of Integrated Optoelectronics,
    College of Electronic Science and Engineering, Jilin University,
    Changchun 130012, China}

\author{Lei Wang}
\email{leiwang1987@jlu.edu.cn}
\affiliation{State Key Laboratory of Integrated Optoelectronics,
    College of Electronic Science and Engineering, Jilin University,
    Changchun 130012, China}

\author{Hong-Bo Sun}
\email{hbsun@tsinghua.edu.cn}
\affiliation{State Key Laboratory of Precision Measurement Technology and
  Instruments, Department of Precision Instrument, Tsinghua University, Beijing
  100084, China}

\begin{abstract}
Optical energy flow can form a rich variety of topological textures, yet
switching their topological charge at will as the field evolves remains an open
problem.
Here we use spin--orbit interaction in a uniaxial crystal to drive complementary
changes in the profiles of two counterpropagating, circularly polarized vortex
Bessel beams.
As a result, the Poynting-vector skyrmion number oscillates periodically between
$+1$ and $-1$.
Saddle--focus singularities of the energy flow connect skyrmions in distinct
topological states.
Between transverse planes through successive singularities, Poynting streamlines
wind into torus knots whose handedness alternates with the skyrmion number.
By varying the angular momentum orders, the material, and the focusing
conditions, we obtain a range of transverse and longitudinal energy-flow
patterns.
Combining the intrinsic properties of the medium with the design of structured
light thus offers a new way to control the topology of optical energy flow.
\end{abstract}
\maketitle

\textit{Introduction.---}Optical energy flow, described by the Poynting
vector~\cite{Jackson1999}, is central to our understanding of the spatial
structure of light~\cite{Forbes2021StructuredLight,Yan2026StructuringFlows} and
energy transport~\cite{Berry2009OpticalCurrents,Bekshaev2011EnergyFlow}.
It plays an important role in optical
trapping~\cite{Ashkin1986,Yang2021OpticalTrapping}, optical
communications~\cite{Wang2012OAMCommunication,Bozinovic2013}, and
vortex-assisted waveguiding~\cite{Pryamikov2020WaveGuiding}.
Recent advances in subwavelength control of optical
fields~\cite{Lim2026Multidimensional} and in structured
light~\cite{He2022HigherDimensional} have drawn growing attention to the
topology of the Poynting vector field.
Studies of energy-flow singularities~\cite{Novitsky2009PoyntingSingularities,%
Tribelsky2022PoyntingSingularities,Tribelsky2024Symmetry},
circulation~\cite{Kotlyar2024EnergyFlows}, and
vortices~\cite{Kumar2013PoyntingTopology,Stafeev2021ToroidalEnergy} have
revealed an intrinsic link between the geometry of an optical field and energy
transport, providing a physical basis for new approaches to optical manipulation
and information processing.

Poynting-vector skyrmions, a recently discovered class of nontrivial textures of
the normalized energy flow in a transverse
plane~\cite{Wang2024,Wang2026DualTextures}, extend both the family of optical
skyrmions~\cite{Tsesses2018,Du2019,Gao2020,Shen2021Supertoroidal} and the range
of known energy-flow topologies.
These topological quasiparticles offer a new perspective on momentum exchange
between light and matter~\cite{Bliokh2017Media}.
Their integer topological invariants may also provide a robust means of encoding
information in the presence of
perturbations~\cite{Shen2024Review,Cheng2026,Wang2025IntegerArithmetic}.
Yet these applications remain severely limited by our inability to switch the
topological charge of a Poynting-vector skyrmion at will during propagation.
The difficulty is that the charge depends on the three-component direction field across the entire cross section.
For textures defined by local polarization, such as Stokes skyrmions,
metasurfaces can shape the polarization field precisely enough to induce
stepwise changes in topological charge during propagation~\cite{Vogliardi2026}.
The energy flow at each point, however, depends on the electric and magnetic
fields produced by the superposition of plane waves across the angular
spectrum~\cite{Bekshaev2015TwoWave}.
Changing even one plane-wave component alters the interference pattern and the
flow direction at many points near the focus, making independent control at each
point difficult.

In this Letter, we show how to reverse a skyrmion's topological charge at fixed
vorticity by controlling a single binary degree of freedom, its polarity. 
The optical properties of a medium can themselves shape the spatial distribution of optical spin, even in disordered systems~\cite{KP2026}.
We exploit spin--orbit interaction in a uniaxial
crystal~\cite{Brasselet2009,Bliokh2015,Aleksanyan2016} to drive periodic
reversals of the Poynting-vector skyrmion number, opening a new route to
controlling energy-flow topology.
Further analysis reveals that three-dimensional saddle--focus singularities in
the energy flow~\cite{Tribelsky2022PoyntingSingularities} connect skyrmion
textures of different charges.
Transverse planes through these singularities divide the skyrmion tube into
cells. Within each cell, Poynting streamlines wind into torus
knots~\cite{Janowicz2026EnergyFlow}.
Here the skyrmion number determines their handedness.
Finally, we extend the construction to general combinations of orbital angular
momentum orders and derive a criterion for regular topological oscillations in
different media and under different focusing conditions.

\textit{Optical-field construction.---}In a transverse plane, a Poynting-vector
skyrmion is described by the continuously varying unit vector field
$\mathbf{n}=\mathbf{P}/|\mathbf{P}|$, where
$\mathbf{P}=\tfrac{1}{2}\operatorname{Re}\!\left[\mathbf{E}\times\mathbf{H}^{*}\right]$.
Its topological charge, or skyrmion number~\cite{Wang2024,Shen2024Review},
\begin{equation}
  N_{\mathrm{sk}}
  = \frac{1}{4\pi}\iint_{\Sigma}
    \mathbf{n}\cdot\left(\partial_x\mathbf{n}\times\partial_y\mathbf{n}\right)
    \,\mathrm{d} x\,\mathrm{d} y,
  \label{eq1}
\end{equation}
is the signed number of times $\mathbf{n}$ covers the unit sphere as $(x,y)$ ranges
over $\Sigma$.
If $\mathbf{n}$ is rotationally symmetric about the optical axis, Eq.~\eqref{eq1}
reduces to
\begin{equation}
  N_{\mathrm{sk}}=pm.
  \label{eq:Nsk-pm}
\end{equation}
The polarity $p=[n_z(0)-n_z(r_b)]/2$ specifies the boundary conditions on the
longitudinal component at the center and at the skyrmion radius $r_b$.
The vorticity $m=(2\pi)^{-1}\oint_C\mathrm{d}\arg(n_x+\mathrm{i} n_y)$ measures the winding of
the transverse component of $\mathbf{n}$ along a closed loop $C$ encircling the center
within the skyrmion.
The helicity $\gamma=\arg(n_x+\mathrm{i} n_y)-m\phi$, where $\phi$ is the azimuthal
angle, describes the internal twist of the
texture~\cite{Shen2024Review,Cheng2026}.
Supplemental Fig.~S1~\cite{SupplementalMaterial} illustrates how $p$, $m$, and
$\gamma$ shape the texture.
Equation~\eqref{eq:Nsk-pm} reduces topological switching to control of a single
binary degree of freedom.
For a rotationally symmetric skyrmion of fixed vorticity $m$, exchanging the
flow directions at the center and boundary reverses the polarity $p$ and hence
the sign of $N_{\mathrm{sk}}$.

We first construct a Poynting-vector skyrmion in free space with $p=1$, $m=1$,
and hence $N_{\mathrm{sk}}=1$ (Supplemental
Fig.~S2~\cite{SupplementalMaterial}).
We choose two counterpropagating circularly polarized Bessel-type beams of equal
amplitude~\cite{Bliokh2015,Allen1992,Durnin1987,Gori1987}, with incident modes
$(\ell_1,\sigma_1)=(0,1)$ and $(\ell_2,\sigma_2)=(2,-1)$.
For these modes, the orbital angular momentum order $\ell$ gives the winding
number of the vortex phase, and the spin projections $\sigma=+1$ and $-1$ denote
left- and right-circular polarization, respectively~\cite{BliokhNori2015}
(Supplemental Note~1~\cite{SupplementalMaterial}).
With rotationally symmetric illumination and focusing optics, the axial
component of the total angular momentum, $j=\ell+\sigma$, is conserved.
Upon focusing, the $\ell=0$ beam concentrates the energy flow on axis, whereas
the $|\ell|>0$ beam concentrates it off
axis~\cite{Bliokh2010Nonparaxial,Ghosh2024CanonicalPoynting}.
Superposing a bright-core mode and a dark-core vortex has also been used to
generate spin skyrmions~\cite{Feng2026GPA} and Stokes
skyrmions~\cite{Gao2020,He2024Metafibers}.
Here the two beams dominate the flow at the center and boundary, respectively,
giving $n_z(0)=+1$, $n_z(r_b)=-1$, and thus $p=1$.

\begin{figure}[t]
  \centering
  \includegraphics[pagebox=cropbox,width=\columnwidth]{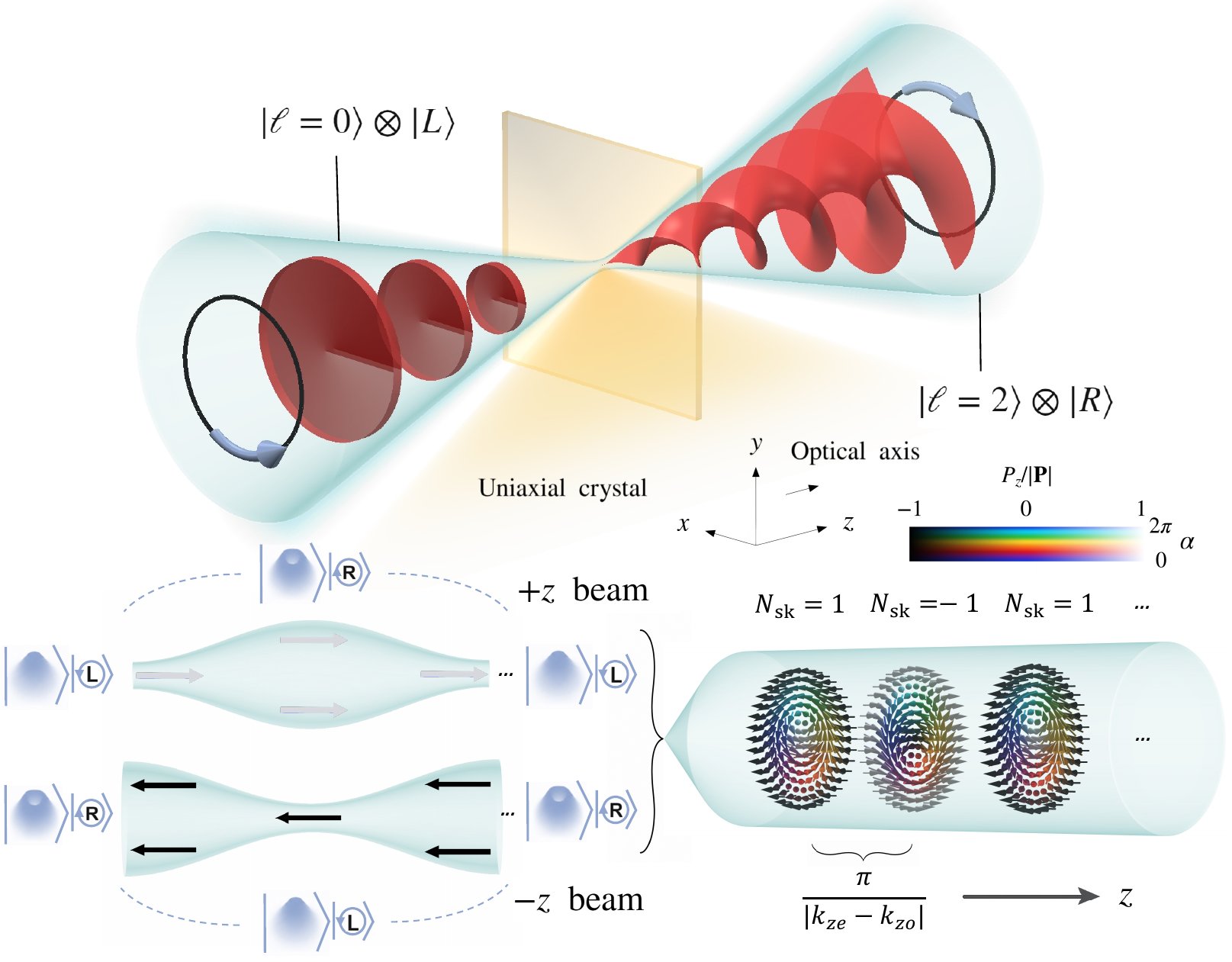}
  \caption{Mechanism of periodic reversal of the Poynting-vector skyrmion number.
    Through spin--orbit interaction in a uniaxial crystal, two counterpropagating,
    circularly polarized vortex Bessel beams alternately dominate the flow on axis
    and at the periphery.
    The skyrmion number $N_{\mathrm{sk}}$ switches between $+1$ and $-1$ at
    intervals of $\pi/|k_{ze}-k_{zo}|$.
    Throughout, brightness encodes $n_z=P_z/|\mathbf{P}|$ and hue encodes the azimuth
    of the transverse flow, $\alpha=\arg(n_x+\mathrm{i} n_y)$.}
  \label{figure1}
\end{figure}

Birefringence unlocks the polarity. When the two beams enter a uniaxial crystal with its optic axis along $z$
[Fig.~\ref{figure1}], the vorticity remains $m=1$, while $p$ oscillates between
$+1$ and $-1$ along $z$.
The ordinary ($o$) and extraordinary ($e$) eigenwaves accumulate a relative
phase $\Delta\Phi=(k_{ze}-k_{zo})z$ during propagation.
For an incident mode $(\ell,\sigma)$, the angular spectrum of the transverse
electric field evolves as
\begin{equation}
  \begin{aligned}
    \widetilde{\mathbf{E}}_{\perp}\propto{}&
    \mathrm{e}^{\mathrm{i}\ell\phi_k}\Bigl[
    \left(A_e \mathrm{e}^{\mathrm{i}\Delta\Phi}+A_o\right)\mathbf{e}_\sigma\\
    &{}+\left(A_e \mathrm{e}^{\mathrm{i}\Delta\Phi}-A_o\right)
    \mathrm{e}^{2\mathrm{i}\sigma\phi_k}\mathbf{e}_{-\sigma}
    \Bigr].
  \end{aligned}
  \label{eq:angular-spectrum}
\end{equation}
Here $\phi_k$ is the azimuth in wave-vector space, $\mathbf{e}_{\pm\sigma}$ are
the circular polarization basis vectors, and $A_o$ and $A_e$ are the transverse
amplitudes of the $o$ and $e$ waves, respectively.
As the relative phase builds up, the weights of the two circularly polarized
components change.
The component of opposite circular polarization acquires an additional vortex
phase factor $\mathrm{e}^{2\mathrm{i}\sigma\phi_k}$, converting $(\ell,\sigma)$ into
$(\ell+2\sigma,-\sigma)$.
In each beam, this component precisely matches the incident mode of the other.
The two beams thus cycle between filled-core and nearly hollow profiles,
alternately dominating the energy flow at the skyrmion center and boundary.
Each exchange of roles reverses the polarity $p$ and switches $N_{\mathrm{sk}}$
between $+1$ and $-1$.
The electromagnetic fields are derived in Supplemental
Note~2~\cite{SupplementalMaterial}.
In the ideal Bessel-beam approximation, substituting the normalized energy flow
into Eq.~\eqref{eq1} yields
\begin{equation}
  N_{\mathrm{sk}}(z)
  =
  \operatorname{sgn}\!\left\{
  \cos\!\left[
  (k_{zo}-k_{ze})
  \left(d_0+\frac{z_{\mathrm{sh}}}{2}\right)
  \right]Z(z)
  \right\},
  \label{eq:Nsk_quantized_basic}
\end{equation}
where $d_0$ is half the crystal thickness and $z_{\mathrm{sh}}$ is the relative
axial displacement of the $-z$ beam (Supplemental
Note~3~\cite{SupplementalMaterial}). The function $Z(z)$ describes the axial
modulation of the longitudinal energy flow (Supplemental
Note~4~\cite{SupplementalMaterial}).
Its zeros mark the reversal planes.
Equation~\eqref{eq:Nsk_quantized_basic} shows that reversals of the skyrmion
number are governed entirely by sign changes of the one-dimensional function
$Z(z)$.

\begin{figure*}[t]
  \centering
  \includegraphics[pagebox=cropbox,width=\textwidth]{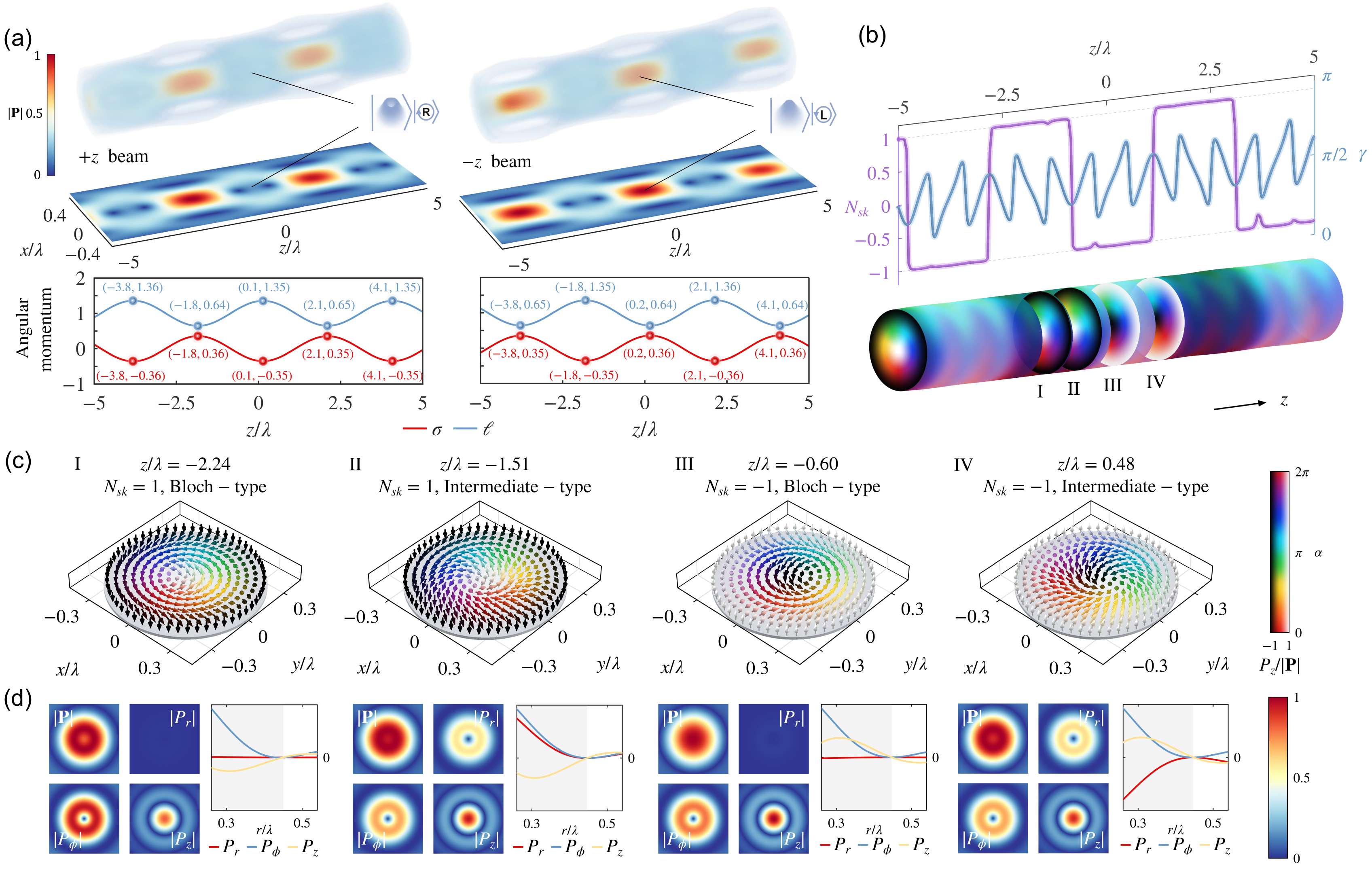}
  \caption{Evolution of the counterpropagating beam profiles and the
    Poynting-vector skyrmions along $z$.
    (a) Three-dimensional energy flow and $xz$ sections for the $+z$ and $-z$ beams,
    with their spin and orbital angular momentum orders versus $z$.
    (b) Three-dimensional skyrmion tube in the superposed field, with skyrmion
    number $N_{\mathrm{sk}}$ and helicity $\gamma$ versus $z$.
    (c) Representative skyrmion textures at $z/\lambda=-2.24,-1.51,-0.60,0.48$.
    (d) Transverse maps of $|\mathbf{P}|$, $|P_r|$, $|P_\phi|$, and $|P_z|$ in these
    planes and radial profiles near the boundary. Gray shading marks the skyrmion
    interior ($r<r_b$).
    The simulations use a narrow annular input angular spectrum with energy
    uniformly distributed over
    $\theta\in[\theta_{\max}-\Delta\theta,\theta_{\max}]$~%
    \cite{Durnin1987,Gori1987,DurninMiceliEberly1987}.
    We take $n_o=1.455$, $n_e=1.600$, $n_1=1.515$ (refractive index of the incident
    medium), $\mathrm{NA}=1.37$, $\Delta\theta=0.02\,\mathrm{rad}$, $d_0=10\lambda$,
    and $z_{\mathrm{sh}}=3.646\lambda$, where $\lambda$ is the vacuum wavelength.}
  \label{figure2}
\end{figure*}

\textit{Phenomenology.---}The numerical results in Fig.~\ref{figure2} confirm
this picture.
The energy-flow profiles of the two beams remain complementary throughout
[Fig.~\ref{figure2}(a)].
Near $z=0$, the $+z$ beam has a nearly hollow core and the $-z$ beam a filled
core.
At $z=2\lambda$, the profiles are interchanged.
The angular momentum curves below the profiles give $\ell\approx0.65$ and
$\sigma\approx0.35$ for the filled core, and $\ell\approx1.35$ and
$\sigma\approx-0.35$ for the nearly hollow core.
The longitudinal field components generated by tight focusing and the unequal
amplitudes of the $o$ and $e$ branches prevent complete spin--orbit conversion.
The conversion nevertheless suffices for the beams to exchange roles in
directing the flow at the center and boundary.
Each beam retains its axial total angular momentum $j=1$, and the two beams
satisfy the complementary relations $\ell_1+\ell_2=2$ and $\sigma_1+\sigma_2=0$.

In the superposed field [Fig.~\ref{figure2}(b)], $N_{\mathrm{sk}}$ switches
periodically between $+1$ and $-1$, while the helicity $\gamma$ varies
continuously with $z$ between approximately $0.28\pi$ and $0.74\pi$.
Even at fixed charge, the texture continues to twist.
In planes~I and II of Fig.~\ref{figure2}(c), the energy flow points along $+z$
at the center and along $-z$ at the boundary, giving $N_{\mathrm{sk}}=+1$.
These directions reverse in planes~III and IV, giving $N_{\mathrm{sk}}=-1$.
In planes~I and III, the transverse flow is purely azimuthal, producing
Bloch-type textures.
In planes~II and IV, it acquires outward and inward radial components,
respectively, producing intermediate-type textures.
No N\'eel-type texture appears during the evolution (Supplemental
Note~5~\cite{SupplementalMaterial}).

Figure~\ref{figure2}(d) shows the energy-flow distributions in the four planes.
In all four, the total flow is concentrated near the axis, while $|P_\phi|$
forms a ring.
The radial component vanishes throughout the Bloch-type textures.
In the intermediate-type textures, $|P_r|$ forms a pronounced ring, with $P_r$
of opposite sign in planes~II and IV.
As the skyrmion boundary is approached from within, the transverse components
decay faster than the longitudinal one, leaving $P_z$ to determine the limiting
direction of the normalized field.
The discontinuity in this direction across the boundary topologically separates
the skyrmion from the surrounding field (Supplemental
Fig.~S3~\cite{SupplementalMaterial}).

\begin{figure}[t]
  \centering
  \includegraphics[pagebox=cropbox,width=\columnwidth]{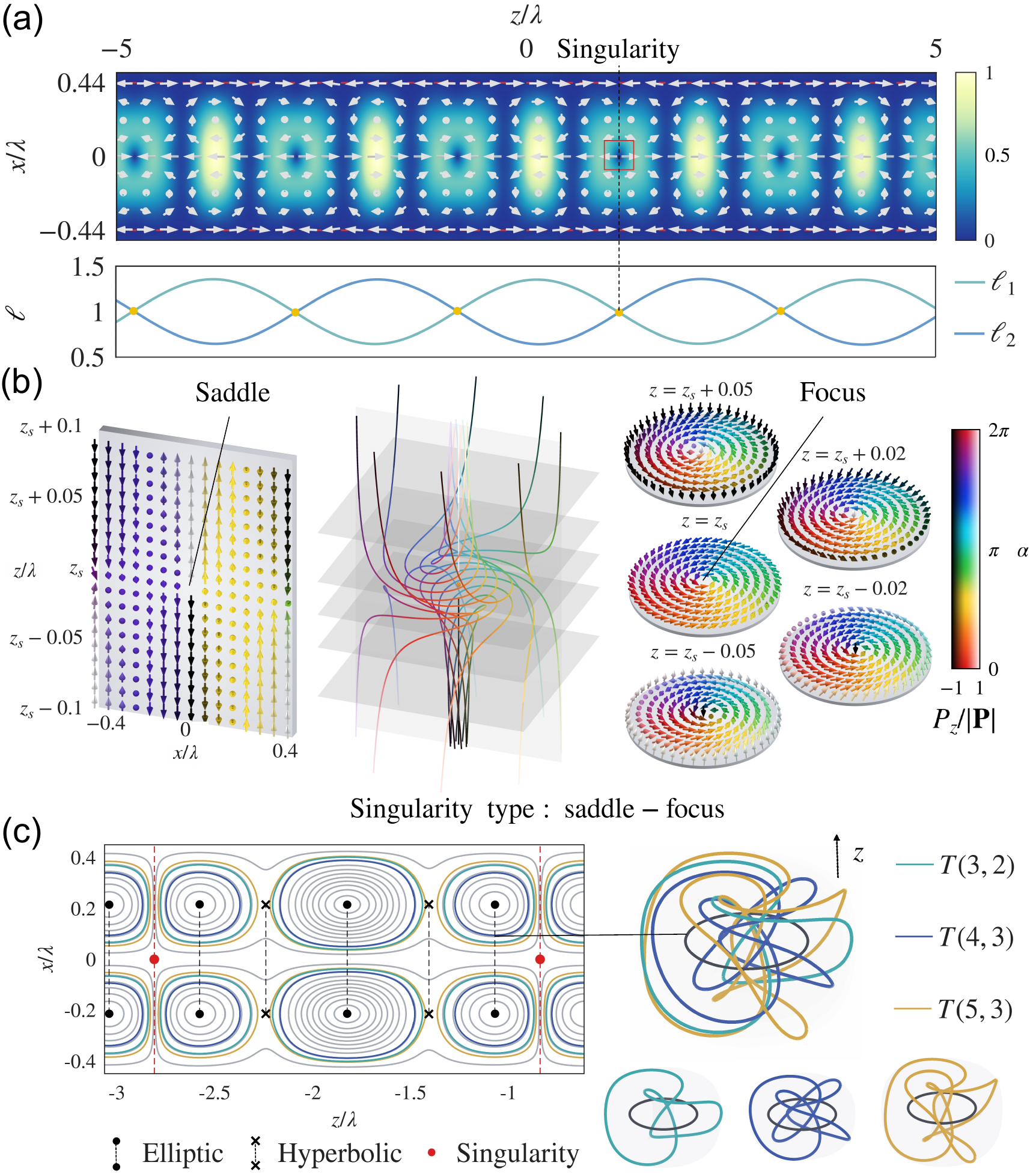}
  \caption{Energy-flow singularities and torus knots.
    (a) Energy-flow magnitude and direction in the $xz$ plane and orbital angular
    momentum $\ell$ of each beam versus $z$. Each crossing of the two curves marks a
    singularity.
    (b) Detail of the singularity at $z=z_s$ marked in (a). The three-dimensional
    streamlines (center) spiral as they converge and diverge. The $xz$ section
    (left) shows a saddle.
    The $xy$ sections (right) are taken, from bottom to top, at $z_s-0.05\lambda$,
    $z_s-0.02\lambda$, $z_s$, $z_s+0.02\lambda$, and $z_s+0.05\lambda$. At $z_s$,
    the flow spirals into a focus.
    (c) Meridional circulation between the planes through adjacent singularities
    (red dashed lines, left) and representative torus knots traced by Poynting
    streamlines in three dimensions (right).}
  \label{figure3}
\end{figure}

\textit{Topological mechanism.---}Rotational symmetry confines the on-axis energy
flow to the $z$ axis, so a reversal of the skyrmion polarity requires an on-axis
singularity.
In Fig.~\ref{figure3}(a), the singularities form a periodic array with spacing
$\pi/|k_{ze}-k_{zo}|\approx1.97\lambda$, connecting skyrmions of different
charges.
The singularities are in one-to-one correspondence with the crossings of the two
orbital angular momentum curves.
At these crossings, where $\ell_1=\ell_2=1$, the beams have the same modal
composition and propagate in opposite directions.
Their longitudinal energy flows cancel on axis, producing a singularity.

In the $xz$ plane through the singularity, the flow converges toward it along
$x$ and diverges from it along $z$, forming a saddle [Fig.~\ref{figure3}(b),
left].
Rotational symmetry gives the same structure in the $yz$ plane.
In the $xy$ plane, the flow spirals inward around the axis, forming a focus
[Fig.~\ref{figure3}(b), right].
Together, the saddle in longitudinal sections and the focus in the transverse
plane form a three-dimensional saddle--focus
singularity~\cite{Tribelsky2022PoyntingSingularities} [Fig.~\ref{figure3}(b),
center].
Linearization and eigenvalue analysis establish this classification rigorously
(Supplemental Note~6~\cite{SupplementalMaterial}).
In the transverse plane through the singularity, the flow is purely transverse
off axis. On axis, its direction is undefined.
Beyond this plane, the saddle flow reestablishes the longitudinal component
throughout the texture, now with the opposite sign.
The normalized energy-flow field then wraps the unit sphere with the opposite
orientation, reversing the skyrmion number.

The transverse planes through the singularities divide the skyrmion tube into
cells.
To see how the flow winds in three dimensions, we follow the Poynting
streamlines within a single cell.
The left panel of Fig.~\ref{figure3}(c) shows the meridional circulation in an
$xz$ section.
The flow circulates around elliptic equilibria, and separatrices through
hyperbolic equilibria divide neighboring circulation
regions~\cite{Speetjens2014LagrangianTransport} (Supplemental
Note~7~\cite{SupplementalMaterial}).
Two equilibria related by reflection across the $z$ axis in this section
correspond to a single circular streamline in three dimensions.
As the flow completes a meridional circuit, it also winds about the $z$ axis.
We quantify this winding by the rotation number~\cite{Bogoyavlenskij2017Moduli}
\begin{equation}
  \iota=\frac{|\Delta\phi|}{2\pi}
  =\frac{1}{2\pi}
  \left|\oint
  \frac{P_\phi(r,z)}
  {r\sqrt{P_r^2(r,z)+P_z^2(r,z)}}
  \,\mathrm{d} l\right|,
  \label{eq:flow_rotation_number}
\end{equation}
where $\mathrm{d} l$ is the arc-length element along the projected meridional orbit.
If $\iota=a/b$ for coprime integers $a,b>1$, the streamline closes after $b$
meridional circuits and $a$ azimuthal turns, forming a nontrivial torus knot
$T(a,b)$~\cite{Oberti2019VortexKnots} (Supplemental
Fig.~S4~\cite{SupplementalMaterial}).
Infinitely many types of torus knots can form around each elliptic closed
streamline (Supplemental Note~7~\cite{SupplementalMaterial}).
Figure~\ref{figure3}(c) illustrates three of them, $T(3,2)$, $T(4,3)$, and
$T(5,3)$.
The sign of $N_{\mathrm{sk}}$ sets the direction of meridional circulation, and
the sign of the total angular momentum sets the direction of azimuthal winding.
Together they determine the handedness of the knot,
$\chi=N_{\mathrm{sk}}\operatorname{sgn}(\ell+\sigma)$ (Supplemental
Note~7~\cite{SupplementalMaterial}).
Corresponding torus knots in adjacent cells are therefore mirror images.

\begin{figure}[t]
  \centering
  \includegraphics[pagebox=cropbox,width=\columnwidth]{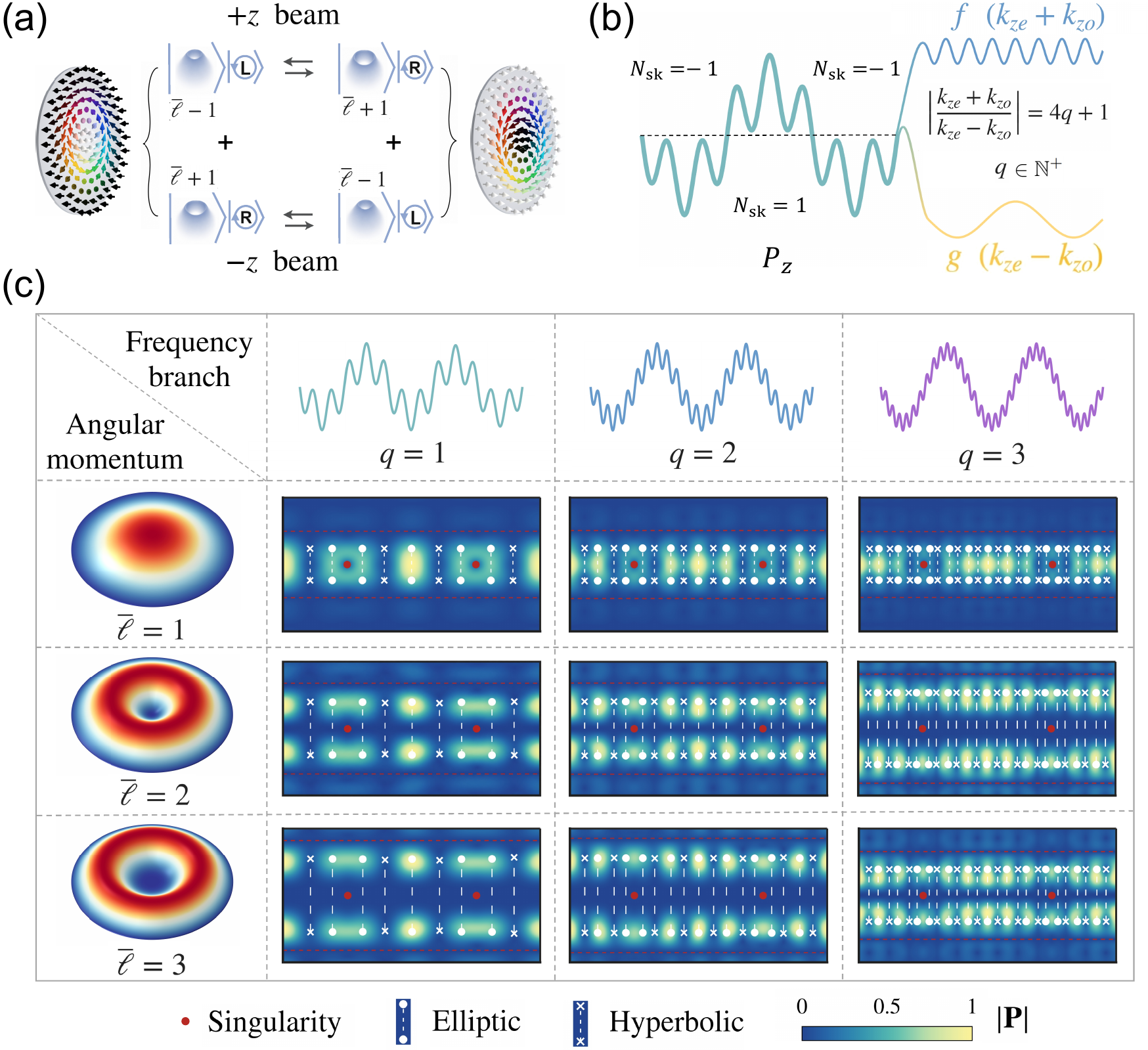}
  \caption{Extension to other orbital angular momentum orders and control of
    longitudinal spatial frequencies.
    (a) For any nonzero integer $\bar\ell$, counterpropagating beams in the
    complementary spin--orbit modes $(\bar\ell-1,+1)$ and $(\bar\ell+1,-1)$ form
    skyrmions with $N_{\mathrm{sk}}=\pm1$. The case $\bar\ell>0$ is shown.
    (b) Difference-frequency ($g$) and sum-frequency ($f$) contributions to $P_z$.
    Regular topological oscillations require a frequency ratio of $4q+1$.
    (c) Energy-flow magnitude in the $xz$ plane for $\bar\ell=1,2,3$ (rows) and
    $q=1,2,3$ (columns). Between reversal planes, $2q+1$ elliptic and $2q$
    hyperbolic closed streamlines alternate. Red dashed lines mark the skyrmion
    boundary $x=\pm r_b$.}
  \label{figure4}
\end{figure}

\textit{Generalization.---}Oscillations of the skyrmion number extend beyond the
particular mode pair considered above.
For any nonzero integer $\bar\ell$, we may choose the spin--orbit modes
$(\ell_1,\sigma_1)=(\bar\ell-1,+1)$ and $(\ell_2,\sigma_2)=(\bar\ell+1,-1)$.
Their orbital angular momentum orders differ by $2$, exactly compensating for
the change in spin angular momentum upon conversion between left- and
right-circular polarization.
The two beams can therefore undergo complementary conversion between these
modes, alternately dominating the longitudinal energy flow near the axis and at
the boundary and driving periodic reversals of $N_{\mathrm{sk}}$
[Fig.~\ref{figure4}(a)].
For $\bar\ell\neq\pm1$, the total energy flow vanishes identically on axis.
Its limiting direction nevertheless allows us to extend the normalized field
continuously to the axis~\cite{Rao2024Bessel}, completing the skyrmion texture
(Supplemental Note~8~\cite{SupplementalMaterial}).

We also derive a general rule for selecting the material and focusing
parameters.
The principal refractive indices $n_o$ and $n_e$, together with the numerical
aperture $\mathrm{NA}$, determine the axial wave numbers of the ordinary and
extraordinary waves.
These wave numbers govern spin--orbit mode conversion and the longitudinal
evolution of the energy-flow texture.
In the narrow-annulus approximation [Fig.~\ref{figure4}(b)], the longitudinal
flow at every radius splits into two terms whose spatial frequencies are the
difference and sum of these wave numbers,
\begin{equation}
  \begin{aligned}
    P_z(r,z)={}&
    A_\Delta(r)\cos\!\left[
    |k_{ze}-k_{zo}|
    \left(z+\frac{z_{\mathrm{sh}}}{2}\right)
    \right]\\
    &{}+A_\Sigma(r)\cos\!\left[
    (k_{ze}+k_{zo})
    \left(z+\frac{z_{\mathrm{sh}}}{2}\right)
    \right].
  \end{aligned}
  \label{eq:twofreq_full_radius}
\end{equation}
Supplemental Note~9~\cite{SupplementalMaterial} gives the expressions for
$A_\Delta(r)$ and $A_\Sigma(r)$.
The difference-frequency term sets the spacing between successive topological
reversals, while the sum-frequency term shapes the energy flow between them.

For the longitudinal energy flow to reverse at intervals of
$\pi/|k_{ze}-k_{zo}|$, the sum- and difference-frequency terms must cross zero
simultaneously at the intended reversal planes, and no additional zeros may
occur between them.
The first requirement constrains the sum frequency to be an odd multiple of the
difference frequency, either $4q+1$ or $4q+3$.
The second yields the amplitude condition
\begin{equation}
  0<
  \frac{A_\Sigma}{A_\Delta}
  <
  \left[
  -\min_{0\le u\le 1}
  \frac{\cos\left[\left|
  \frac{k_{ze}+k_{zo}}
  {k_{ze}-k_{zo}}
  \right|\arccos u\right]}{u}
  \right]^{-1},
  \label{eq:amplitude}
\end{equation}
where
$u=\cos\!\left[|k_{ze}-k_{zo}|\left(z+\frac{z_{\mathrm{sh}}}{2}\right)\right]$.
The amplitude condition thus excludes the $4q+3$ branch. The remaining frequency
ratios must satisfy
\begin{equation}
  \left|
  \frac{k_{ze}+k_{zo}}
  {k_{ze}-k_{zo}}
  \right|
  =4q+1,
  \qquad q\in\mathbb N^+.
  \label{eq:4q1}
\end{equation}
Supplemental Note~9~\cite{SupplementalMaterial} gives the full derivation, and
Supplemental Fig.~S5~\cite{SupplementalMaterial} shows the results of the
parameter scan.

Figure~\ref{figure4}(c) shows $xz$ sections of the total energy flow for
different values of $\bar\ell$ and $q$.
Increasing $\bar\ell$ shifts the flow distribution radially outward and makes
the dark core on axis more pronounced.
The index $q$ controls the longitudinal structure of the flow.
Within each cell, which spans half a period of the difference-frequency term,
$2q+1$ elliptic closed streamlines alternate with $2q$ hyperbolic closed
streamlines.
The former serve as the cores around which torus knots wind, and the latter mark
the boundaries between adjacent circulation regions (Supplemental
Note~10~\cite{SupplementalMaterial}).

\textit{Conclusion.---}We have demonstrated periodic oscillations of the
Poynting-vector skyrmion number between $+1$ and $-1$ along the optical axis.
Spin--orbit interaction in a uniaxial crystal causes the two counterpropagating
beams to exchange roles in directing the flow at the skyrmion center and
boundary. Each exchange reverses the polarity and hence the skyrmion number.
Saddle--focus singularities of the energy flow connect distinct topological
states, while torus knots of Poynting streamlines reveal how the flow winds in
three dimensions.
We have extended this construction to other pairs of orbital angular momentum
orders and derived a general rule for choosing the material and focusing
conditions.
The medium that carries structured light can thus shape the topology of its
energy flow.
Its intrinsic anisotropy provides a key degree of freedom for this control and
opens a route to encoding information in integer topological charges.

\begin{acknowledgments}
The work was funded by the Original Exploratory Program and National Natural Science Foundation of China (62650067, 62505159). Zhen-Ze Li is grateful for the support from the Youth Talent Promotion Project of the China Association for Science and Technology, Shuimu Tsinghua Scholar Program, and China Postdoctoral Science Foundation (2025T180228, 2024M761640).

\end{acknowledgments}

\textit{Conflicts of interest.---}Authors declare no conflict of interest.

\textit{AI use disclosure.---}We used ChatGPT (OpenAI, versions 5.4 through 6.3)
to help search the literature, write MATLAB code, derive and verify equations,
and translate the manuscript into English.
We specified the scope of the searches, the computational model, and its
parameters, verified the cited literature and the translation, and checked the
code and its numerical results against the equations in this paper.
The authors take full responsibility for the contents of this paper.

\nocite{Ye2024,RichardsWolf1959,Torok1995,Kumar2022Rotational,%
        Trushkevych2010,Li2005,Alipanah2022}
\bibliography{references}

\begin{thebibliography}{56}%
\makeatletter
\providecommand \@ifxundefined [1]{%
 \@ifx{#1\undefined}
}%
\providecommand \@ifnum [1]{%
 \ifnum #1\expandafter \@firstoftwo
 \else \expandafter \@secondoftwo
 \fi
}%
\providecommand \@ifx [1]{%
 \ifx #1\expandafter \@firstoftwo
 \else \expandafter \@secondoftwo
 \fi
}%
\providecommand \natexlab [1]{#1}%
\providecommand \enquote  [1]{``#1''}%
\providecommand \bibnamefont  [1]{#1}%
\providecommand \bibfnamefont [1]{#1}%
\providecommand \citenamefont [1]{#1}%
\providecommand \href@noop [0]{\@secondoftwo}%
\providecommand \href [0]{\begingroup \@sanitize@url \@href}%
\providecommand \@href[1]{\@@startlink{#1}\@@href}%
\providecommand \@@href[1]{\endgroup#1\@@endlink}%
\providecommand \@sanitize@url [0]{\catcode `\\12\catcode `\$12\catcode `\&12\catcode `\#12\catcode `\^12\catcode `\_12\catcode `\%12\relax}%
\providecommand \@@startlink[1]{}%
\providecommand \@@endlink[0]{}%
\providecommand \url  [0]{\begingroup\@sanitize@url \@url }%
\providecommand \@url [1]{\endgroup\@href {#1}{\urlprefix }}%
\providecommand \urlprefix  [0]{URL }%
\providecommand \Eprint [0]{\href }%
\providecommand \doibase [0]{https://doi.org/}%
\providecommand \selectlanguage [0]{\@gobble}%
\providecommand \bibinfo  [0]{\@secondoftwo}%
\providecommand \bibfield  [0]{\@secondoftwo}%
\providecommand \translation [1]{[#1]}%
\providecommand \BibitemOpen [0]{}%
\providecommand \bibitemStop [0]{}%
\providecommand \bibitemNoStop [0]{.\EOS\space}%
\providecommand \EOS [0]{\spacefactor3000\relax}%
\providecommand \BibitemShut  [1]{\csname bibitem#1\endcsname}%
\let\auto@bib@innerbib\@empty
\bibitem [{\citenamefont {Jackson}(1999)}]{Jackson1999}%
  \BibitemOpen
  \bibfield  {author} {\bibinfo {author} {\bibfnamefont {J.~D.}\ \bibnamefont {Jackson}},\ }\href@noop {} {\emph {\bibinfo {title} {{Classical Electrodynamics}}}},\ \bibinfo {edition} {3rd}\ ed.\ (\bibinfo  {publisher} {Wiley},\ \bibinfo {address} {New York},\ \bibinfo {year} {1999})\BibitemShut {NoStop}%
\bibitem [{\citenamefont {Forbes}\ \emph {et~al.}(2021)\citenamefont {Forbes}, \citenamefont {de~Oliveira},\ and\ \citenamefont {Dennis}}]{Forbes2021StructuredLight}%
  \BibitemOpen
  \bibfield  {author} {\bibinfo {author} {\bibfnamefont {A.}~\bibnamefont {Forbes}}, \bibinfo {author} {\bibfnamefont {M.}~\bibnamefont {de~Oliveira}},\ and\ \bibinfo {author} {\bibfnamefont {M.~R.}\ \bibnamefont {Dennis}},\ }\bibfield  {title} {\bibinfo {title} {{Structured light}},\ }\href@noop {} {\bibfield  {journal} {\bibinfo  {journal} {Nat. Photonics}\ }\textbf {\bibinfo {volume} {15}},\ \bibinfo {pages} {253} (\bibinfo {year} {2021})}\BibitemShut {NoStop}%
\bibitem [{\citenamefont {Yan}\ \emph {et~al.}(2026)\citenamefont {Yan}, \citenamefont {Yuan}, \citenamefont {Gao}, \citenamefont {Chen}, \citenamefont {Ren}, \citenamefont {Wang}, \citenamefont {Ding},\ and\ \citenamefont {Wang}}]{Yan2026StructuringFlows}%
  \BibitemOpen
  \bibfield  {author} {\bibinfo {author} {\bibfnamefont {W.}~\bibnamefont {Yan}}, \bibinfo {author} {\bibfnamefont {Z.}~\bibnamefont {Yuan}}, \bibinfo {author} {\bibfnamefont {Y.}~\bibnamefont {Gao}}, \bibinfo {author} {\bibfnamefont {Z.}~\bibnamefont {Chen}}, \bibinfo {author} {\bibfnamefont {Z.-C.}\ \bibnamefont {Ren}}, \bibinfo {author} {\bibfnamefont {X.-L.}\ \bibnamefont {Wang}}, \bibinfo {author} {\bibfnamefont {J.}~\bibnamefont {Ding}},\ and\ \bibinfo {author} {\bibfnamefont {H.-T.}\ \bibnamefont {Wang}},\ }\bibfield  {title} {\bibinfo {title} {{Structuring light with flows}},\ }\href@noop {} {\bibfield  {journal} {\bibinfo  {journal} {Nat. Commun.}\ }\textbf {\bibinfo {volume} {17}},\ \bibinfo {pages} {1817} (\bibinfo {year} {2026})}\BibitemShut {NoStop}%
\bibitem [{\citenamefont {Berry}(2009)}]{Berry2009OpticalCurrents}%
  \BibitemOpen
  \bibfield  {author} {\bibinfo {author} {\bibfnamefont {M.~V.}\ \bibnamefont {Berry}},\ }\bibfield  {title} {\bibinfo {title} {{Optical currents}},\ }\href@noop {} {\bibfield  {journal} {\bibinfo  {journal} {J. Opt. A: Pure Appl. Opt.}\ }\textbf {\bibinfo {volume} {11}},\ \bibinfo {pages} {094001} (\bibinfo {year} {2009})}\BibitemShut {NoStop}%
\bibitem [{\citenamefont {Bekshaev}\ \emph {et~al.}(2011)\citenamefont {Bekshaev}, \citenamefont {Bliokh},\ and\ \citenamefont {Soskin}}]{Bekshaev2011EnergyFlow}%
  \BibitemOpen
  \bibfield  {author} {\bibinfo {author} {\bibfnamefont {A.}~\bibnamefont {Bekshaev}}, \bibinfo {author} {\bibfnamefont {K.~Y.}\ \bibnamefont {Bliokh}},\ and\ \bibinfo {author} {\bibfnamefont {M.}~\bibnamefont {Soskin}},\ }\bibfield  {title} {\bibinfo {title} {{Internal flows and energy circulation in light beams}},\ }\href@noop {} {\bibfield  {journal} {\bibinfo  {journal} {J. Opt.}\ }\textbf {\bibinfo {volume} {13}},\ \bibinfo {pages} {053001} (\bibinfo {year} {2011})}\BibitemShut {NoStop}%
\bibitem [{\citenamefont {Ashkin}\ \emph {et~al.}(1986)\citenamefont {Ashkin}, \citenamefont {Dziedzic}, \citenamefont {Bjorkholm},\ and\ \citenamefont {Chu}}]{Ashkin1986}%
  \BibitemOpen
  \bibfield  {author} {\bibinfo {author} {\bibfnamefont {A.}~\bibnamefont {Ashkin}}, \bibinfo {author} {\bibfnamefont {J.~M.}\ \bibnamefont {Dziedzic}}, \bibinfo {author} {\bibfnamefont {J.~E.}\ \bibnamefont {Bjorkholm}},\ and\ \bibinfo {author} {\bibfnamefont {S.}~\bibnamefont {Chu}},\ }\bibfield  {title} {\bibinfo {title} {{Observation of a single-beam gradient force optical trap for dielectric particles}},\ }\href@noop {} {\bibfield  {journal} {\bibinfo  {journal} {Opt. Lett.}\ }\textbf {\bibinfo {volume} {11}},\ \bibinfo {pages} {288} (\bibinfo {year} {1986})}\BibitemShut {NoStop}%
\bibitem [{\citenamefont {Yang}\ \emph {et~al.}(2021)\citenamefont {Yang}, \citenamefont {Ren}, \citenamefont {Chen}, \citenamefont {Arita},\ and\ \citenamefont {Rosales-Guzm\'an}}]{Yang2021OpticalTrapping}%
  \BibitemOpen
  \bibfield  {author} {\bibinfo {author} {\bibfnamefont {Y.}~\bibnamefont {Yang}}, \bibinfo {author} {\bibfnamefont {Y.-X.}\ \bibnamefont {Ren}}, \bibinfo {author} {\bibfnamefont {M.}~\bibnamefont {Chen}}, \bibinfo {author} {\bibfnamefont {Y.}~\bibnamefont {Arita}},\ and\ \bibinfo {author} {\bibfnamefont {C.}~\bibnamefont {Rosales-Guzm\'an}},\ }\bibfield  {title} {\bibinfo {title} {{Optical trapping with structured light: A review}},\ }\href@noop {} {\bibfield  {journal} {\bibinfo  {journal} {Adv. Photonics}\ }\textbf {\bibinfo {volume} {3}},\ \bibinfo {pages} {034001} (\bibinfo {year} {2021})}\BibitemShut {NoStop}%
\bibitem [{\citenamefont {Wang}\ \emph {et~al.}(2012)\citenamefont {Wang}, \citenamefont {Yang}, \citenamefont {Fazal}, \citenamefont {Ahmed}, \citenamefont {Yan}, \citenamefont {Huang}, \citenamefont {Ren}, \citenamefont {Yue}, \citenamefont {Dolinar}, \citenamefont {Tur},\ and\ \citenamefont {Willner}}]{Wang2012OAMCommunication}%
  \BibitemOpen
  \bibfield  {author} {\bibinfo {author} {\bibfnamefont {J.}~\bibnamefont {Wang}}, \bibinfo {author} {\bibfnamefont {J.-Y.}\ \bibnamefont {Yang}}, \bibinfo {author} {\bibfnamefont {I.~M.}\ \bibnamefont {Fazal}}, \bibinfo {author} {\bibfnamefont {N.}~\bibnamefont {Ahmed}}, \bibinfo {author} {\bibfnamefont {Y.}~\bibnamefont {Yan}}, \bibinfo {author} {\bibfnamefont {H.}~\bibnamefont {Huang}}, \bibinfo {author} {\bibfnamefont {Y.}~\bibnamefont {Ren}}, \bibinfo {author} {\bibfnamefont {Y.}~\bibnamefont {Yue}}, \bibinfo {author} {\bibfnamefont {S.}~\bibnamefont {Dolinar}}, \bibinfo {author} {\bibfnamefont {M.}~\bibnamefont {Tur}},\ and\ \bibinfo {author} {\bibfnamefont {A.~E.}\ \bibnamefont {Willner}},\ }\bibfield  {title} {\bibinfo {title} {{Terabit free-space data transmission employing orbital angular momentum multiplexing}},\ }\href@noop {} {\bibfield  {journal} {\bibinfo  {journal} {Nat. Photonics}\ }\textbf {\bibinfo {volume} {6}},\ \bibinfo {pages} {488} (\bibinfo {year} {2012})}\BibitemShut {NoStop}%
\bibitem [{\citenamefont {Bozinovic}\ \emph {et~al.}(2013)\citenamefont {Bozinovic}, \citenamefont {Yue}, \citenamefont {Ren}, \citenamefont {Tur}, \citenamefont {Kristensen}, \citenamefont {Huang}, \citenamefont {Willner},\ and\ \citenamefont {Ramachandran}}]{Bozinovic2013}%
  \BibitemOpen
  \bibfield  {author} {\bibinfo {author} {\bibfnamefont {N.}~\bibnamefont {Bozinovic}}, \bibinfo {author} {\bibfnamefont {Y.}~\bibnamefont {Yue}}, \bibinfo {author} {\bibfnamefont {Y.}~\bibnamefont {Ren}}, \bibinfo {author} {\bibfnamefont {M.}~\bibnamefont {Tur}}, \bibinfo {author} {\bibfnamefont {P.}~\bibnamefont {Kristensen}}, \bibinfo {author} {\bibfnamefont {H.}~\bibnamefont {Huang}}, \bibinfo {author} {\bibfnamefont {A.~E.}\ \bibnamefont {Willner}},\ and\ \bibinfo {author} {\bibfnamefont {S.}~\bibnamefont {Ramachandran}},\ }\bibfield  {title} {\bibinfo {title} {{Terabit-scale orbital angular momentum mode division multiplexing in fibers}},\ }\href@noop {} {\bibfield  {journal} {\bibinfo  {journal} {Science}\ }\textbf {\bibinfo {volume} {340}},\ \bibinfo {pages} {1545} (\bibinfo {year} {2013})}\BibitemShut {NoStop}%
\bibitem [{\citenamefont {Pryamikov}\ \emph {et~al.}(2020)\citenamefont {Pryamikov}, \citenamefont {Alagashev}, \citenamefont {Falkovich},\ and\ \citenamefont {Turitsyn}}]{Pryamikov2020WaveGuiding}%
  \BibitemOpen
  \bibfield  {author} {\bibinfo {author} {\bibfnamefont {A.}~\bibnamefont {Pryamikov}}, \bibinfo {author} {\bibfnamefont {G.}~\bibnamefont {Alagashev}}, \bibinfo {author} {\bibfnamefont {G.}~\bibnamefont {Falkovich}},\ and\ \bibinfo {author} {\bibfnamefont {S.}~\bibnamefont {Turitsyn}},\ }\bibfield  {title} {\bibinfo {title} {{Light transport and vortex-supported wave-guiding in micro-structured optical fibres}},\ }\href@noop {} {\bibfield  {journal} {\bibinfo  {journal} {Sci. Rep.}\ }\textbf {\bibinfo {volume} {10}},\ \bibinfo {pages} {2507} (\bibinfo {year} {2020})}\BibitemShut {NoStop}%
\bibitem [{\citenamefont {Lim}\ \emph {et~al.}(2026)\citenamefont {Lim}, \citenamefont {Spaegele},\ and\ \citenamefont {Capasso}}]{Lim2026Multidimensional}%
  \BibitemOpen
  \bibfield  {author} {\bibinfo {author} {\bibfnamefont {S.~W.~D.}\ \bibnamefont {Lim}}, \bibinfo {author} {\bibfnamefont {C.~M.}\ \bibnamefont {Spaegele}},\ and\ \bibinfo {author} {\bibfnamefont {F.}~\bibnamefont {Capasso}},\ }\bibfield  {title} {\bibinfo {title} {{Multidimensional optical singularities and their applications}},\ }\href@noop {} {\bibfield  {journal} {\bibinfo  {journal} {Nat. Rev. Electr. Eng.}\ }\textbf {\bibinfo {volume} {3}},\ \bibinfo {pages} {637} (\bibinfo {year} {2026})}\BibitemShut {NoStop}%
\bibitem [{\citenamefont {He}\ \emph {et~al.}(2022)\citenamefont {He}, \citenamefont {Shen},\ and\ \citenamefont {Forbes}}]{He2022HigherDimensional}%
  \BibitemOpen
  \bibfield  {author} {\bibinfo {author} {\bibfnamefont {C.}~\bibnamefont {He}}, \bibinfo {author} {\bibfnamefont {Y.}~\bibnamefont {Shen}},\ and\ \bibinfo {author} {\bibfnamefont {A.}~\bibnamefont {Forbes}},\ }\bibfield  {title} {\bibinfo {title} {{Towards higher-dimensional structured light}},\ }\href@noop {} {\bibfield  {journal} {\bibinfo  {journal} {Light Sci. Appl.}\ }\textbf {\bibinfo {volume} {11}},\ \bibinfo {pages} {205} (\bibinfo {year} {2022})}\BibitemShut {NoStop}%
\bibitem [{\citenamefont {Novitsky}\ and\ \citenamefont {Barkovsky}(2009)}]{Novitsky2009PoyntingSingularities}%
  \BibitemOpen
  \bibfield  {author} {\bibinfo {author} {\bibfnamefont {A.~V.}\ \bibnamefont {Novitsky}}\ and\ \bibinfo {author} {\bibfnamefont {L.~M.}\ \bibnamefont {Barkovsky}},\ }\bibfield  {title} {\bibinfo {title} {{Poynting singularities in optical dynamic systems}},\ }\href@noop {} {\bibfield  {journal} {\bibinfo  {journal} {Phys. Rev. A}\ }\textbf {\bibinfo {volume} {79}},\ \bibinfo {pages} {033821} (\bibinfo {year} {2009})}\BibitemShut {NoStop}%
\bibitem [{\citenamefont {Tribelsky}\ and\ \citenamefont {Rubinstein}(2022)}]{Tribelsky2022PoyntingSingularities}%
  \BibitemOpen
  \bibfield  {author} {\bibinfo {author} {\bibfnamefont {M.~I.}\ \bibnamefont {Tribelsky}}\ and\ \bibinfo {author} {\bibfnamefont {B.~Y.}\ \bibnamefont {Rubinstein}},\ }\bibfield  {title} {\bibinfo {title} {{Nature of the Poynting vector field singularities in resonant light scattering by nanoparticles}},\ }\href@noop {} {\bibfield  {journal} {\bibinfo  {journal} {Nanomaterials}\ }\textbf {\bibinfo {volume} {12}},\ \bibinfo {pages} {1878} (\bibinfo {year} {2022})}\BibitemShut {NoStop}%
\bibitem [{\citenamefont {Tribelsky}(2024)}]{Tribelsky2024Symmetry}%
  \BibitemOpen
  \bibfield  {author} {\bibinfo {author} {\bibfnamefont {M.~I.}\ \bibnamefont {Tribelsky}},\ }\bibfield  {title} {\bibinfo {title} {{The Poynting vector field singularities: Effects of symmetry and its violation}},\ }\href@noop {} {\bibfield  {journal} {\bibinfo  {journal} {Laser Photonics Rev.}\ }\textbf {\bibinfo {volume} {18}},\ \bibinfo {pages} {2300512} (\bibinfo {year} {2024})}\BibitemShut {NoStop}%
\bibitem [{\citenamefont {Kotlyar}\ \emph {et~al.}(2024)\citenamefont {Kotlyar}, \citenamefont {Kovalev}, \citenamefont {Nalimov}, \citenamefont {Stafeev},\ and\ \citenamefont {Telegin}}]{Kotlyar2024EnergyFlows}%
  \BibitemOpen
  \bibfield  {author} {\bibinfo {author} {\bibfnamefont {V.~V.}\ \bibnamefont {Kotlyar}}, \bibinfo {author} {\bibfnamefont {A.~A.}\ \bibnamefont {Kovalev}}, \bibinfo {author} {\bibfnamefont {A.~G.}\ \bibnamefont {Nalimov}}, \bibinfo {author} {\bibfnamefont {S.~S.}\ \bibnamefont {Stafeev}},\ and\ \bibinfo {author} {\bibfnamefont {A.~M.}\ \bibnamefont {Telegin}},\ }\bibfield  {title} {\bibinfo {title} {{Transverse and longitudinal energy flows in a sharp focus of vortex and cylindrical vector beams}},\ }\href@noop {} {\bibfield  {journal} {\bibinfo  {journal} {Appl. Sci.}\ }\textbf {\bibinfo {volume} {14}},\ \bibinfo {pages} {6305} (\bibinfo {year} {2024})}\BibitemShut {NoStop}%
\bibitem [{\citenamefont {Kumar}\ and\ \citenamefont {Viswanathan}(2013)}]{Kumar2013PoyntingTopology}%
  \BibitemOpen
  \bibfield  {author} {\bibinfo {author} {\bibfnamefont {V.}~\bibnamefont {Kumar}}\ and\ \bibinfo {author} {\bibfnamefont {N.~K.}\ \bibnamefont {Viswanathan}},\ }\bibfield  {title} {\bibinfo {title} {{Topological structures in the Poynting vector field: An experimental realization}},\ }\href@noop {} {\bibfield  {journal} {\bibinfo  {journal} {Opt. Lett.}\ }\textbf {\bibinfo {volume} {38}},\ \bibinfo {pages} {3886} (\bibinfo {year} {2013})}\BibitemShut {NoStop}%
\bibitem [{\citenamefont {Stafeev}\ \emph {et~al.}(2021)\citenamefont {Stafeev}, \citenamefont {Kozlova},\ and\ \citenamefont {Kotlyar}}]{Stafeev2021ToroidalEnergy}%
  \BibitemOpen
  \bibfield  {author} {\bibinfo {author} {\bibfnamefont {S.~S.}\ \bibnamefont {Stafeev}}, \bibinfo {author} {\bibfnamefont {E.~S.}\ \bibnamefont {Kozlova}},\ and\ \bibinfo {author} {\bibfnamefont {V.~V.}\ \bibnamefont {Kotlyar}},\ }\bibfield  {title} {\bibinfo {title} {{Toroidal vortices of energy in tightly focused second-order cylindrical vector beams}},\ }\href@noop {} {\bibfield  {journal} {\bibinfo  {journal} {Photonics}\ }\textbf {\bibinfo {volume} {8}},\ \bibinfo {pages} {301} (\bibinfo {year} {2021})}\BibitemShut {NoStop}%
\bibitem [{\citenamefont {Wang}\ \emph {et~al.}(2024)\citenamefont {Wang}, \citenamefont {Zhou}, \citenamefont {Zheng}, \citenamefont {Sun}, \citenamefont {Cao}, \citenamefont {Song}, \citenamefont {Deng}, \citenamefont {Qin}, \citenamefont {Cao},\ and\ \citenamefont {Li}}]{Wang2024}%
  \BibitemOpen
  \bibfield  {author} {\bibinfo {author} {\bibfnamefont {S.}~\bibnamefont {Wang}}, \bibinfo {author} {\bibfnamefont {Z.}~\bibnamefont {Zhou}}, \bibinfo {author} {\bibfnamefont {Z.}~\bibnamefont {Zheng}}, \bibinfo {author} {\bibfnamefont {J.}~\bibnamefont {Sun}}, \bibinfo {author} {\bibfnamefont {H.}~\bibnamefont {Cao}}, \bibinfo {author} {\bibfnamefont {S.}~\bibnamefont {Song}}, \bibinfo {author} {\bibfnamefont {Z.-L.}\ \bibnamefont {Deng}}, \bibinfo {author} {\bibfnamefont {F.}~\bibnamefont {Qin}}, \bibinfo {author} {\bibfnamefont {Y.}~\bibnamefont {Cao}},\ and\ \bibinfo {author} {\bibfnamefont {X.}~\bibnamefont {Li}},\ }\bibfield  {title} {\bibinfo {title} {{Topological structures of energy flow: Poynting vector skyrmions}},\ }\href@noop {} {\bibfield  {journal} {\bibinfo  {journal} {Phys. Rev. Lett.}\ }\textbf {\bibinfo {volume} {133}},\ \bibinfo {pages} {073802} (\bibinfo {year} {2024})}\BibitemShut {NoStop}%
\bibitem [{\citenamefont {Wang}\ \emph {et~al.}(2026)\citenamefont {Wang}, \citenamefont {Zhou}, \citenamefont {Zhu}, \citenamefont {Sun}, \citenamefont {Mao}, \citenamefont {Wang}, \citenamefont {Song}, \citenamefont {Deng}, \citenamefont {Cao}, \citenamefont {Qin}, \citenamefont {Wu}, \citenamefont {Ren},\ and\ \citenamefont {Li}}]{Wang2026DualTextures}%
  \BibitemOpen
  \bibfield  {author} {\bibinfo {author} {\bibfnamefont {S.}~\bibnamefont {Wang}}, \bibinfo {author} {\bibfnamefont {Z.}~\bibnamefont {Zhou}}, \bibinfo {author} {\bibfnamefont {Y.}~\bibnamefont {Zhu}}, \bibinfo {author} {\bibfnamefont {J.}~\bibnamefont {Sun}}, \bibinfo {author} {\bibfnamefont {J.}~\bibnamefont {Mao}}, \bibinfo {author} {\bibfnamefont {M.}~\bibnamefont {Wang}}, \bibinfo {author} {\bibfnamefont {S.}~\bibnamefont {Song}}, \bibinfo {author} {\bibfnamefont {Z.-L.}\ \bibnamefont {Deng}}, \bibinfo {author} {\bibfnamefont {Y.}~\bibnamefont {Cao}}, \bibinfo {author} {\bibfnamefont {F.}~\bibnamefont {Qin}}, \bibinfo {author} {\bibfnamefont {Y.}~\bibnamefont {Wu}}, \bibinfo {author} {\bibfnamefont {X.}~\bibnamefont {Ren}},\ and\ \bibinfo {author} {\bibfnamefont {X.}~\bibnamefont {Li}},\ }\bibfield  {title} {\bibinfo {title} {{Unveiling spin and Poynting dual textures of an optical skyrmionic tube in free space}},\ }\href@noop {} {\bibfield  {journal} {\bibinfo  {journal} {Phys. Rev. Lett.}\ }\textbf
  {\bibinfo {volume} {136}},\ \bibinfo {pages} {223803} (\bibinfo {year} {2026})}\BibitemShut {NoStop}%
\bibitem [{\citenamefont {Tsesses}\ \emph {et~al.}(2018)\citenamefont {Tsesses}, \citenamefont {Ostrovsky}, \citenamefont {Cohen}, \citenamefont {Gjonaj}, \citenamefont {Lindner},\ and\ \citenamefont {Bartal}}]{Tsesses2018}%
  \BibitemOpen
  \bibfield  {author} {\bibinfo {author} {\bibfnamefont {S.}~\bibnamefont {Tsesses}}, \bibinfo {author} {\bibfnamefont {E.}~\bibnamefont {Ostrovsky}}, \bibinfo {author} {\bibfnamefont {K.}~\bibnamefont {Cohen}}, \bibinfo {author} {\bibfnamefont {B.}~\bibnamefont {Gjonaj}}, \bibinfo {author} {\bibfnamefont {N.~H.}\ \bibnamefont {Lindner}},\ and\ \bibinfo {author} {\bibfnamefont {G.}~\bibnamefont {Bartal}},\ }\bibfield  {title} {\bibinfo {title} {{Optical skyrmion lattice in evanescent electromagnetic fields}},\ }\href@noop {} {\bibfield  {journal} {\bibinfo  {journal} {Science}\ }\textbf {\bibinfo {volume} {361}},\ \bibinfo {pages} {993} (\bibinfo {year} {2018})}\BibitemShut {NoStop}%
\bibitem [{\citenamefont {Du}\ \emph {et~al.}(2019)\citenamefont {Du}, \citenamefont {Yang}, \citenamefont {Zayats},\ and\ \citenamefont {Yuan}}]{Du2019}%
  \BibitemOpen
  \bibfield  {author} {\bibinfo {author} {\bibfnamefont {L.}~\bibnamefont {Du}}, \bibinfo {author} {\bibfnamefont {A.}~\bibnamefont {Yang}}, \bibinfo {author} {\bibfnamefont {A.~V.}\ \bibnamefont {Zayats}},\ and\ \bibinfo {author} {\bibfnamefont {X.}~\bibnamefont {Yuan}},\ }\bibfield  {title} {\bibinfo {title} {{Deep-subwavelength features of photonic skyrmions in a confined electromagnetic field with orbital angular momentum}},\ }\href@noop {} {\bibfield  {journal} {\bibinfo  {journal} {Nat. Phys.}\ }\textbf {\bibinfo {volume} {15}},\ \bibinfo {pages} {650} (\bibinfo {year} {2019})}\BibitemShut {NoStop}%
\bibitem [{\citenamefont {Gao}\ \emph {et~al.}(2020)\citenamefont {Gao}, \citenamefont {Speirits}, \citenamefont {Castellucci}, \citenamefont {Franke-Arnold}, \citenamefont {Barnett},\ and\ \citenamefont {G\"otte}}]{Gao2020}%
  \BibitemOpen
  \bibfield  {author} {\bibinfo {author} {\bibfnamefont {S.}~\bibnamefont {Gao}}, \bibinfo {author} {\bibfnamefont {F.~C.}\ \bibnamefont {Speirits}}, \bibinfo {author} {\bibfnamefont {F.}~\bibnamefont {Castellucci}}, \bibinfo {author} {\bibfnamefont {S.}~\bibnamefont {Franke-Arnold}}, \bibinfo {author} {\bibfnamefont {S.~M.}\ \bibnamefont {Barnett}},\ and\ \bibinfo {author} {\bibfnamefont {J.~B.}\ \bibnamefont {G\"otte}},\ }\bibfield  {title} {\bibinfo {title} {{Paraxial skyrmionic beams}},\ }\href@noop {} {\bibfield  {journal} {\bibinfo  {journal} {Phys. Rev. A}\ }\textbf {\bibinfo {volume} {102}},\ \bibinfo {pages} {053513} (\bibinfo {year} {2020})}\BibitemShut {NoStop}%
\bibitem [{\citenamefont {Shen}\ \emph {et~al.}(2021)\citenamefont {Shen}, \citenamefont {Hou}, \citenamefont {Papasimakis},\ and\ \citenamefont {Zheludev}}]{Shen2021Supertoroidal}%
  \BibitemOpen
  \bibfield  {author} {\bibinfo {author} {\bibfnamefont {Y.}~\bibnamefont {Shen}}, \bibinfo {author} {\bibfnamefont {Y.}~\bibnamefont {Hou}}, \bibinfo {author} {\bibfnamefont {N.}~\bibnamefont {Papasimakis}},\ and\ \bibinfo {author} {\bibfnamefont {N.~I.}\ \bibnamefont {Zheludev}},\ }\bibfield  {title} {\bibinfo {title} {{Supertoroidal light pulses as electromagnetic skyrmions propagating in free space}},\ }\href@noop {} {\bibfield  {journal} {\bibinfo  {journal} {Nat. Commun.}\ }\textbf {\bibinfo {volume} {12}},\ \bibinfo {pages} {5891} (\bibinfo {year} {2021})}\BibitemShut {NoStop}%
\bibitem [{\citenamefont {Bliokh}\ \emph {et~al.}(2017)\citenamefont {Bliokh}, \citenamefont {Bekshaev},\ and\ \citenamefont {Nori}}]{Bliokh2017Media}%
  \BibitemOpen
  \bibfield  {author} {\bibinfo {author} {\bibfnamefont {K.~Y.}\ \bibnamefont {Bliokh}}, \bibinfo {author} {\bibfnamefont {A.~Y.}\ \bibnamefont {Bekshaev}},\ and\ \bibinfo {author} {\bibfnamefont {F.}~\bibnamefont {Nori}},\ }\bibfield  {title} {\bibinfo {title} {{Optical momentum, spin, and angular momentum in dispersive media}},\ }\href@noop {} {\bibfield  {journal} {\bibinfo  {journal} {Phys. Rev. Lett.}\ }\textbf {\bibinfo {volume} {119}},\ \bibinfo {pages} {073901} (\bibinfo {year} {2017})}\BibitemShut {NoStop}%
\bibitem [{\citenamefont {Shen}\ \emph {et~al.}(2024)\citenamefont {Shen}, \citenamefont {Zhang}, \citenamefont {Shi}, \citenamefont {Du}, \citenamefont {Yuan},\ and\ \citenamefont {Zayats}}]{Shen2024Review}%
  \BibitemOpen
  \bibfield  {author} {\bibinfo {author} {\bibfnamefont {Y.}~\bibnamefont {Shen}}, \bibinfo {author} {\bibfnamefont {Q.}~\bibnamefont {Zhang}}, \bibinfo {author} {\bibfnamefont {P.}~\bibnamefont {Shi}}, \bibinfo {author} {\bibfnamefont {L.}~\bibnamefont {Du}}, \bibinfo {author} {\bibfnamefont {X.}~\bibnamefont {Yuan}},\ and\ \bibinfo {author} {\bibfnamefont {A.~V.}\ \bibnamefont {Zayats}},\ }\bibfield  {title} {\bibinfo {title} {{Optical skyrmions and other topological quasiparticles of light}},\ }\href@noop {} {\bibfield  {journal} {\bibinfo  {journal} {Nat. Photonics}\ }\textbf {\bibinfo {volume} {18}},\ \bibinfo {pages} {15} (\bibinfo {year} {2024})}\BibitemShut {NoStop}%
\bibitem [{\citenamefont {Cheng}\ \emph {et~al.}(2026)\citenamefont {Cheng}, \citenamefont {Rao}, \citenamefont {Ye}, \citenamefont {Zhao}, \citenamefont {Che}, \citenamefont {Liu}, \citenamefont {Wang},\ and\ \citenamefont {Shi}}]{Cheng2026}%
  \BibitemOpen
  \bibfield  {author} {\bibinfo {author} {\bibfnamefont {C.}~\bibnamefont {Cheng}}, \bibinfo {author} {\bibfnamefont {L.}~\bibnamefont {Rao}}, \bibinfo {author} {\bibfnamefont {J.}~\bibnamefont {Ye}}, \bibinfo {author} {\bibfnamefont {X.}~\bibnamefont {Zhao}}, \bibinfo {author} {\bibfnamefont {Z.}~\bibnamefont {Che}}, \bibinfo {author} {\bibfnamefont {W.}~\bibnamefont {Liu}}, \bibinfo {author} {\bibfnamefont {J.}~\bibnamefont {Wang}},\ and\ \bibinfo {author} {\bibfnamefont {L.}~\bibnamefont {Shi}},\ }\bibfield  {title} {\bibinfo {title} {{Navigating optical skyrmions---from historical origins to applications: Tutorial}},\ }\href@noop {} {\bibfield  {journal} {\bibinfo  {journal} {Adv. Opt. Photonics}\ }\textbf {\bibinfo {volume} {18}},\ \bibinfo {pages} {1} (\bibinfo {year} {2026})}\BibitemShut {NoStop}%
\bibitem [{\citenamefont {Wang}\ \emph {et~al.}(2025)\citenamefont {Wang}, \citenamefont {Ma}, \citenamefont {Zhang}, \citenamefont {Zhao}, \citenamefont {Cai}, \citenamefont {Qiu}, \citenamefont {Dong},\ and\ \citenamefont {He}}]{Wang2025IntegerArithmetic}%
  \BibitemOpen
  \bibfield  {author} {\bibinfo {author} {\bibfnamefont {A.~A.}\ \bibnamefont {Wang}}, \bibinfo {author} {\bibfnamefont {Y.}~\bibnamefont {Ma}}, \bibinfo {author} {\bibfnamefont {Y.}~\bibnamefont {Zhang}}, \bibinfo {author} {\bibfnamefont {Z.}~\bibnamefont {Zhao}}, \bibinfo {author} {\bibfnamefont {Y.}~\bibnamefont {Cai}}, \bibinfo {author} {\bibfnamefont {X.}~\bibnamefont {Qiu}}, \bibinfo {author} {\bibfnamefont {B.}~\bibnamefont {Dong}},\ and\ \bibinfo {author} {\bibfnamefont {C.}~\bibnamefont {He}},\ }\bibfield  {title} {\bibinfo {title} {{Perturbation-resilient integer arithmetic using optical skyrmions}},\ }\href@noop {} {\bibfield  {journal} {\bibinfo  {journal} {Nat. Photonics}\ }\textbf {\bibinfo {volume} {19}},\ \bibinfo {pages} {1367} (\bibinfo {year} {2025})}\BibitemShut {NoStop}%
\bibitem [{\citenamefont {Vogliardi}\ \emph {et~al.}(2026)\citenamefont {Vogliardi}, \citenamefont {Bonaldo}, \citenamefont {{Dal Zilio}}, \citenamefont {Apolloni}, \citenamefont {Romanato},\ and\ \citenamefont {Ruffato}}]{Vogliardi2026}%
  \BibitemOpen
  \bibfield  {author} {\bibinfo {author} {\bibfnamefont {A.}~\bibnamefont {Vogliardi}}, \bibinfo {author} {\bibfnamefont {D.}~\bibnamefont {Bonaldo}}, \bibinfo {author} {\bibfnamefont {S.}~\bibnamefont {{Dal Zilio}}}, \bibinfo {author} {\bibfnamefont {V.}~\bibnamefont {Apolloni}}, \bibinfo {author} {\bibfnamefont {F.}~\bibnamefont {Romanato}},\ and\ \bibinfo {author} {\bibfnamefont {G.}~\bibnamefont {Ruffato}},\ }\bibfield  {title} {\bibinfo {title} {{Optical skyrmions with tunable or reconfigurable topology using spin-decoupled metaoptics}},\ }\href@noop {} {\bibfield  {journal} {\bibinfo  {journal} {Laser Photonics Rev.}\ }\textbf {\bibinfo {volume} {20}},\ \bibinfo {pages} {e02773} (\bibinfo {year} {2026})}\BibitemShut {NoStop}%
\bibitem [{\citenamefont {Bekshaev}\ \emph {et~al.}(2015)\citenamefont {Bekshaev}, \citenamefont {Bliokh},\ and\ \citenamefont {Nori}}]{Bekshaev2015TwoWave}%
  \BibitemOpen
  \bibfield  {author} {\bibinfo {author} {\bibfnamefont {A.~Y.}\ \bibnamefont {Bekshaev}}, \bibinfo {author} {\bibfnamefont {K.~Y.}\ \bibnamefont {Bliokh}},\ and\ \bibinfo {author} {\bibfnamefont {F.}~\bibnamefont {Nori}},\ }\bibfield  {title} {\bibinfo {title} {{Transverse spin and momentum in two-wave interference}},\ }\href@noop {} {\bibfield  {journal} {\bibinfo  {journal} {Phys. Rev. X}\ }\textbf {\bibinfo {volume} {5}},\ \bibinfo {pages} {011039} (\bibinfo {year} {2015})}\BibitemShut {NoStop}%
\bibitem [{\citenamefont {Chen}\ \emph {et~al.}(2026)\citenamefont {Chen}, \citenamefont {Li}, \citenamefont {Bai},\ and\ \citenamefont {Sun}}]{KP2026}%
  \BibitemOpen
  \bibfield  {author} {\bibinfo {author} {\bibfnamefont {K.-P.}\ \bibnamefont {Chen}}, \bibinfo {author} {\bibfnamefont {Z.-Z.}\ \bibnamefont {Li}}, \bibinfo {author} {\bibfnamefont {B.}~\bibnamefont {Bai}},\ and\ \bibinfo {author} {\bibfnamefont {H.-B.}\ \bibnamefont {Sun}},\ }\bibfield  {title} {\bibinfo {title} {On the origin of {Brownian} spin-locking},\ }\bibfield  {journal} {\bibinfo  {journal} {Nat. Mater.}\ }\href {https://doi.org/10.1038/s41563-026-02804-2} {10.1038/s41563-026-02804-2} (\bibinfo {year} {2026})\BibitemShut {NoStop}%
\bibitem [{\citenamefont {Brasselet}\ \emph {et~al.}(2009)\citenamefont {Brasselet}, \citenamefont {Izdebskaya}, \citenamefont {Shvedov}, \citenamefont {Desyatnikov}, \citenamefont {Krolikowski},\ and\ \citenamefont {Kivshar}}]{Brasselet2009}%
  \BibitemOpen
  \bibfield  {author} {\bibinfo {author} {\bibfnamefont {E.}~\bibnamefont {Brasselet}}, \bibinfo {author} {\bibfnamefont {Y.}~\bibnamefont {Izdebskaya}}, \bibinfo {author} {\bibfnamefont {V.}~\bibnamefont {Shvedov}}, \bibinfo {author} {\bibfnamefont {A.~S.}\ \bibnamefont {Desyatnikov}}, \bibinfo {author} {\bibfnamefont {W.}~\bibnamefont {Krolikowski}},\ and\ \bibinfo {author} {\bibfnamefont {Y.~S.}\ \bibnamefont {Kivshar}},\ }\bibfield  {title} {\bibinfo {title} {{Dynamics of optical spin-orbit coupling in uniaxial crystals}},\ }\href@noop {} {\bibfield  {journal} {\bibinfo  {journal} {Opt. Lett.}\ }\textbf {\bibinfo {volume} {34}},\ \bibinfo {pages} {1021} (\bibinfo {year} {2009})}\BibitemShut {NoStop}%
\bibitem [{\citenamefont {Bliokh}\ \emph {et~al.}(2015)\citenamefont {Bliokh}, \citenamefont {Rodr{\'\i}guez-Fortu{\~n}o}, \citenamefont {Nori},\ and\ \citenamefont {Zayats}}]{Bliokh2015}%
  \BibitemOpen
  \bibfield  {author} {\bibinfo {author} {\bibfnamefont {K.~Y.}\ \bibnamefont {Bliokh}}, \bibinfo {author} {\bibfnamefont {F.~J.}\ \bibnamefont {Rodr{\'\i}guez-Fortu{\~n}o}}, \bibinfo {author} {\bibfnamefont {F.}~\bibnamefont {Nori}},\ and\ \bibinfo {author} {\bibfnamefont {A.~V.}\ \bibnamefont {Zayats}},\ }\bibfield  {title} {\bibinfo {title} {{Spin--orbit interactions of light}},\ }\href@noop {} {\bibfield  {journal} {\bibinfo  {journal} {Nat. Photonics}\ }\textbf {\bibinfo {volume} {9}},\ \bibinfo {pages} {796} (\bibinfo {year} {2015})}\BibitemShut {NoStop}%
\bibitem [{\citenamefont {Aleksanyan}\ and\ \citenamefont {Brasselet}(2016)}]{Aleksanyan2016}%
  \BibitemOpen
  \bibfield  {author} {\bibinfo {author} {\bibfnamefont {A.}~\bibnamefont {Aleksanyan}}\ and\ \bibinfo {author} {\bibfnamefont {E.}~\bibnamefont {Brasselet}},\ }\bibfield  {title} {\bibinfo {title} {{Spin--orbit photonic interaction engineering of Bessel beams}},\ }\href@noop {} {\bibfield  {journal} {\bibinfo  {journal} {Optica}\ }\textbf {\bibinfo {volume} {3}},\ \bibinfo {pages} {167} (\bibinfo {year} {2016})}\BibitemShut {NoStop}%
\bibitem [{\citenamefont {Janowicz}\ and\ \citenamefont {Or{\l}owski}()}]{Janowicz2026EnergyFlow}%
  \BibitemOpen
  \bibfield  {author} {\bibinfo {author} {\bibfnamefont {M.}~\bibnamefont {Janowicz}}\ and\ \bibinfo {author} {\bibfnamefont {A.}~\bibnamefont {Or{\l}owski}},\ }\href@noop {} {\bibinfo {title} {{Energy-flow bubbles at the Schwarzschild horizon and their Regge-pole clock}}},\ \Eprint {https://arxiv.org/abs/2611.20200} {arXiv:2611.20200} \BibitemShut {NoStop}%
\bibitem [{Sup()}]{SupplementalMaterial}%
  \BibitemOpen
  \bibinfo {note} {See Supplemental Material at [URL will be inserted by publisher] for an analysis of spin--orbit mode conversion and derivations of the expressions for the focal electromagnetic fields, the Poynting vector, and the skyrmion number. It also discusses the effective longitudinal displacement of the beams, the absence of N\'eel-type textures, energy-flow singularities at topological charge reversals, the closure of Poynting streamlines into torus knots, the conditions for regular topological oscillations, and how the distribution of knots depends on the parameter branch. The supplementary figures illustrate different skyrmion textures, a free-space optical field configuration with a constant skyrmion number, the skyrmion boundary, and the geometry of representative torus knots. They also show the results of a scan over material and focusing parameters for regular topological oscillations. The Supplemental Material includes
  Refs.~\cite{Ye2024,RichardsWolf1959,Torok1995,Kumar2022Rotational,Trushkevych2010,Li2005,Alipanah2022}.}\BibitemShut {Stop}%
\bibitem [{\citenamefont {Allen}\ \emph {et~al.}(1992)\citenamefont {Allen}, \citenamefont {Beijersbergen}, \citenamefont {Spreeuw},\ and\ \citenamefont {Woerdman}}]{Allen1992}%
  \BibitemOpen
  \bibfield  {author} {\bibinfo {author} {\bibfnamefont {L.}~\bibnamefont {Allen}}, \bibinfo {author} {\bibfnamefont {M.~W.}\ \bibnamefont {Beijersbergen}}, \bibinfo {author} {\bibfnamefont {R.~J.~C.}\ \bibnamefont {Spreeuw}},\ and\ \bibinfo {author} {\bibfnamefont {J.~P.}\ \bibnamefont {Woerdman}},\ }\bibfield  {title} {\bibinfo {title} {{Orbital angular momentum of light and the transformation of Laguerre--Gaussian laser modes}},\ }\href@noop {} {\bibfield  {journal} {\bibinfo  {journal} {Phys. Rev. A}\ }\textbf {\bibinfo {volume} {45}},\ \bibinfo {pages} {8185} (\bibinfo {year} {1992})}\BibitemShut {NoStop}%
\bibitem [{\citenamefont {Durnin}(1987)}]{Durnin1987}%
  \BibitemOpen
  \bibfield  {author} {\bibinfo {author} {\bibfnamefont {J.}~\bibnamefont {Durnin}},\ }\bibfield  {title} {\bibinfo {title} {{Exact solutions for nondiffracting beams. I. The scalar theory}},\ }\href@noop {} {\bibfield  {journal} {\bibinfo  {journal} {J. Opt. Soc. Am. A}\ }\textbf {\bibinfo {volume} {4}},\ \bibinfo {pages} {651} (\bibinfo {year} {1987})}\BibitemShut {NoStop}%
\bibitem [{\citenamefont {Gori}\ \emph {et~al.}(1987)\citenamefont {Gori}, \citenamefont {Guattari},\ and\ \citenamefont {Padovani}}]{Gori1987}%
  \BibitemOpen
  \bibfield  {author} {\bibinfo {author} {\bibfnamefont {F.}~\bibnamefont {Gori}}, \bibinfo {author} {\bibfnamefont {G.}~\bibnamefont {Guattari}},\ and\ \bibinfo {author} {\bibfnamefont {C.}~\bibnamefont {Padovani}},\ }\bibfield  {title} {\bibinfo {title} {{Bessel--Gauss beams}},\ }\href@noop {} {\bibfield  {journal} {\bibinfo  {journal} {Opt. Commun.}\ }\textbf {\bibinfo {volume} {64}},\ \bibinfo {pages} {491} (\bibinfo {year} {1987})}\BibitemShut {NoStop}%
\bibitem [{\citenamefont {Bliokh}\ and\ \citenamefont {Nori}(2015)}]{BliokhNori2015}%
  \BibitemOpen
  \bibfield  {author} {\bibinfo {author} {\bibfnamefont {K.~Y.}\ \bibnamefont {Bliokh}}\ and\ \bibinfo {author} {\bibfnamefont {F.}~\bibnamefont {Nori}},\ }\bibfield  {title} {\bibinfo {title} {{Transverse and longitudinal angular momenta of light}},\ }\href@noop {} {\bibfield  {journal} {\bibinfo  {journal} {Phys. Rep.}\ }\textbf {\bibinfo {volume} {592}},\ \bibinfo {pages} {1} (\bibinfo {year} {2015})}\BibitemShut {NoStop}%
\bibitem [{\citenamefont {Bliokh}\ \emph {et~al.}(2010)\citenamefont {Bliokh}, \citenamefont {Alonso}, \citenamefont {Ostrovskaya},\ and\ \citenamefont {Aiello}}]{Bliokh2010Nonparaxial}%
  \BibitemOpen
  \bibfield  {author} {\bibinfo {author} {\bibfnamefont {K.~Y.}\ \bibnamefont {Bliokh}}, \bibinfo {author} {\bibfnamefont {M.~A.}\ \bibnamefont {Alonso}}, \bibinfo {author} {\bibfnamefont {E.~A.}\ \bibnamefont {Ostrovskaya}},\ and\ \bibinfo {author} {\bibfnamefont {A.}~\bibnamefont {Aiello}},\ }\bibfield  {title} {\bibinfo {title} {{Angular momenta and spin--orbit interaction of nonparaxial light in free space}},\ }\href@noop {} {\bibfield  {journal} {\bibinfo  {journal} {Phys. Rev. A}\ }\textbf {\bibinfo {volume} {82}},\ \bibinfo {pages} {063825} (\bibinfo {year} {2010})}\BibitemShut {NoStop}%
\bibitem [{\citenamefont {Ghosh}\ \emph {et~al.}(2024)\citenamefont {Ghosh}, \citenamefont {Daniel}, \citenamefont {Gorzkowski}, \citenamefont {Bekshaev}, \citenamefont {Lapkiewicz},\ and\ \citenamefont {Bliokh}}]{Ghosh2024CanonicalPoynting}%
  \BibitemOpen
  \bibfield  {author} {\bibinfo {author} {\bibfnamefont {B.}~\bibnamefont {Ghosh}}, \bibinfo {author} {\bibfnamefont {A.}~\bibnamefont {Daniel}}, \bibinfo {author} {\bibfnamefont {B.}~\bibnamefont {Gorzkowski}}, \bibinfo {author} {\bibfnamefont {A.~Y.}\ \bibnamefont {Bekshaev}}, \bibinfo {author} {\bibfnamefont {R.}~\bibnamefont {Lapkiewicz}},\ and\ \bibinfo {author} {\bibfnamefont {K.~Y.}\ \bibnamefont {Bliokh}},\ }\bibfield  {title} {\bibinfo {title} {{Canonical and Poynting currents in propagation and diffraction of structured light: Tutorial}},\ }\href@noop {} {\bibfield  {journal} {\bibinfo  {journal} {J. Opt. Soc. Am. B}\ }\textbf {\bibinfo {volume} {41}},\ \bibinfo {pages} {1276} (\bibinfo {year} {2024})}\BibitemShut {NoStop}%
\bibitem [{\citenamefont {Feng}\ \emph {et~al.}(2026)\citenamefont {Feng}, \citenamefont {Bai}, \citenamefont {Yang}, \citenamefont {Xie}, \citenamefont {Han}, \citenamefont {Zhang}, \citenamefont {Chen}, \citenamefont {Shen}, \citenamefont {Qiu},\ and\ \citenamefont {Sun}}]{Feng2026GPA}%
  \BibitemOpen
  \bibfield  {author} {\bibinfo {author} {\bibfnamefont {P.-Y.}\ \bibnamefont {Feng}}, \bibinfo {author} {\bibfnamefont {B.}~\bibnamefont {Bai}}, \bibinfo {author} {\bibfnamefont {J.}~\bibnamefont {Yang}}, \bibinfo {author} {\bibfnamefont {X.}~\bibnamefont {Xie}}, \bibinfo {author} {\bibfnamefont {F.}~\bibnamefont {Han}}, \bibinfo {author} {\bibfnamefont {J.-Y.}\ \bibnamefont {Zhang}}, \bibinfo {author} {\bibfnamefont {H.-R.}\ \bibnamefont {Chen}}, \bibinfo {author} {\bibfnamefont {Y.}~\bibnamefont {Shen}}, \bibinfo {author} {\bibfnamefont {C.-W.}\ \bibnamefont {Qiu}},\ and\ \bibinfo {author} {\bibfnamefont {H.-B.}\ \bibnamefont {Sun}},\ }\bibfield  {title} {\bibinfo {title} {{Free-space skyrmions radiated from a geometric phase aperture}},\ }\href@noop {} {\bibfield  {journal} {\bibinfo  {journal} {ACS Nano}\ }\textbf {\bibinfo {volume} {20}},\ \bibinfo {pages} {16769} (\bibinfo {year} {2026})}\BibitemShut {NoStop}%
\bibitem [{\citenamefont {He}\ \emph {et~al.}(2024)\citenamefont {He}, \citenamefont {Meng}, \citenamefont {Wang}, \citenamefont {Zhong}, \citenamefont {Mata-Cervera}, \citenamefont {Li}, \citenamefont {Yan}, \citenamefont {Liu}, \citenamefont {Shen},\ and\ \citenamefont {Xiao}}]{He2024Metafibers}%
  \BibitemOpen
  \bibfield  {author} {\bibinfo {author} {\bibfnamefont {T.}~\bibnamefont {He}}, \bibinfo {author} {\bibfnamefont {Y.}~\bibnamefont {Meng}}, \bibinfo {author} {\bibfnamefont {L.}~\bibnamefont {Wang}}, \bibinfo {author} {\bibfnamefont {H.}~\bibnamefont {Zhong}}, \bibinfo {author} {\bibfnamefont {N.}~\bibnamefont {Mata-Cervera}}, \bibinfo {author} {\bibfnamefont {D.}~\bibnamefont {Li}}, \bibinfo {author} {\bibfnamefont {P.}~\bibnamefont {Yan}}, \bibinfo {author} {\bibfnamefont {Q.}~\bibnamefont {Liu}}, \bibinfo {author} {\bibfnamefont {Y.}~\bibnamefont {Shen}},\ and\ \bibinfo {author} {\bibfnamefont {Q.}~\bibnamefont {Xiao}},\ }\bibfield  {title} {\bibinfo {title} {{Optical skyrmions from metafibers with subwavelength features}},\ }\href@noop {} {\bibfield  {journal} {\bibinfo  {journal} {Nat. Commun.}\ }\textbf {\bibinfo {volume} {15}},\ \bibinfo {pages} {10141} (\bibinfo {year} {2024})}\BibitemShut {NoStop}%
\bibitem [{\citenamefont {Durnin}\ \emph {et~al.}(1987)\citenamefont {Durnin}, \citenamefont {Miceli},\ and\ \citenamefont {Eberly}}]{DurninMiceliEberly1987}%
  \BibitemOpen
  \bibfield  {author} {\bibinfo {author} {\bibfnamefont {J.}~\bibnamefont {Durnin}}, \bibinfo {author} {\bibfnamefont {J.~J.}\ \bibnamefont {Miceli}, \bibfnamefont {Jr.}},\ and\ \bibinfo {author} {\bibfnamefont {J.~H.}\ \bibnamefont {Eberly}},\ }\bibfield  {title} {\bibinfo {title} {{Diffraction-free beams}},\ }\href@noop {} {\bibfield  {journal} {\bibinfo  {journal} {Phys. Rev. Lett.}\ }\textbf {\bibinfo {volume} {58}},\ \bibinfo {pages} {1499} (\bibinfo {year} {1987})}\BibitemShut {NoStop}%
\bibitem [{\citenamefont {Speetjens}\ \emph {et~al.}(2014)\citenamefont {Speetjens}, \citenamefont {Demissie}, \citenamefont {Metcalfe},\ and\ \citenamefont {Clercx}}]{Speetjens2014LagrangianTransport}%
  \BibitemOpen
  \bibfield  {author} {\bibinfo {author} {\bibfnamefont {M.~F.~M.}\ \bibnamefont {Speetjens}}, \bibinfo {author} {\bibfnamefont {E.~A.}\ \bibnamefont {Demissie}}, \bibinfo {author} {\bibfnamefont {G.}~\bibnamefont {Metcalfe}},\ and\ \bibinfo {author} {\bibfnamefont {H.~J.~H.}\ \bibnamefont {Clercx}},\ }\bibfield  {title} {\bibinfo {title} {{Lagrangian transport characteristics of a class of three-dimensional inline-mixing flows with fluid inertia}},\ }\href@noop {} {\bibfield  {journal} {\bibinfo  {journal} {Phys. Fluids}\ }\textbf {\bibinfo {volume} {26}},\ \bibinfo {pages} {113601} (\bibinfo {year} {2014})}\BibitemShut {NoStop}%
\bibitem [{\citenamefont {Bogoyavlenskij}(2017)}]{Bogoyavlenskij2017Moduli}%
  \BibitemOpen
  \bibfield  {author} {\bibinfo {author} {\bibfnamefont {O.}~\bibnamefont {Bogoyavlenskij}},\ }\bibfield  {title} {\bibinfo {title} {{Moduli spaces of vortex knots for an exact fluid flow}},\ }\href@noop {} {\bibfield  {journal} {\bibinfo  {journal} {J. Math. Phys.}\ }\textbf {\bibinfo {volume} {58}},\ \bibinfo {pages} {013101} (\bibinfo {year} {2017})}\BibitemShut {NoStop}%
\bibitem [{\citenamefont {Oberti}\ and\ \citenamefont {Ricca}(2019)}]{Oberti2019VortexKnots}%
  \BibitemOpen
  \bibfield  {author} {\bibinfo {author} {\bibfnamefont {C.}~\bibnamefont {Oberti}}\ and\ \bibinfo {author} {\bibfnamefont {R.~L.}\ \bibnamefont {Ricca}},\ }\bibfield  {title} {\bibinfo {title} {{Influence of winding number on vortex knots dynamics}},\ }\href@noop {} {\bibfield  {journal} {\bibinfo  {journal} {Sci. Rep.}\ }\textbf {\bibinfo {volume} {9}},\ \bibinfo {pages} {17284} (\bibinfo {year} {2019})}\BibitemShut {NoStop}%
\bibitem [{\citenamefont {Rao}(2024)}]{Rao2024Bessel}%
  \BibitemOpen
  \bibfield  {author} {\bibinfo {author} {\bibfnamefont {A.~S.}\ \bibnamefont {Rao}},\ }\bibfield  {title} {\bibinfo {title} {{Optical skyrmions in the Bessel profile}},\ }\href@noop {} {\bibfield  {journal} {\bibinfo  {journal} {J. Opt. Soc. Am. A}\ }\textbf {\bibinfo {volume} {41}},\ \bibinfo {pages} {1059} (\bibinfo {year} {2024})}\BibitemShut {NoStop}%
\bibitem [{\citenamefont {Ye}\ \emph {et~al.}(2024)\citenamefont {Ye}, \citenamefont {Chang}, \citenamefont {Liu}, \citenamefont {Chen}, \citenamefont {Wang}, \citenamefont {Zhou}, \citenamefont {Wei},\ and\ \citenamefont {Wang}}]{Ye2024}%
  \BibitemOpen
  \bibfield  {author} {\bibinfo {author} {\bibfnamefont {S.}~\bibnamefont {Ye}}, \bibinfo {author} {\bibfnamefont {C.}~\bibnamefont {Chang}}, \bibinfo {author} {\bibfnamefont {X.}~\bibnamefont {Liu}}, \bibinfo {author} {\bibfnamefont {R.}~\bibnamefont {Chen}}, \bibinfo {author} {\bibfnamefont {C.}~\bibnamefont {Wang}}, \bibinfo {author} {\bibfnamefont {Z.}~\bibnamefont {Zhou}}, \bibinfo {author} {\bibfnamefont {D.}~\bibnamefont {Wei}},\ and\ \bibinfo {author} {\bibfnamefont {X.}~\bibnamefont {Wang}},\ }\bibfield  {title} {\bibinfo {title} {{Theoretical analysis and correction of a tight focusing field within $z$-cut uniaxial crystals}},\ }\href@noop {} {\bibfield  {journal} {\bibinfo  {journal} {Phys. Rev. Appl.}\ }\textbf {\bibinfo {volume} {22}},\ \bibinfo {pages} {044070} (\bibinfo {year} {2024})}\BibitemShut {NoStop}%
\bibitem [{\citenamefont {Richards}\ and\ \citenamefont {Wolf}(1959)}]{RichardsWolf1959}%
  \BibitemOpen
  \bibfield  {author} {\bibinfo {author} {\bibfnamefont {B.}~\bibnamefont {Richards}}\ and\ \bibinfo {author} {\bibfnamefont {E.}~\bibnamefont {Wolf}},\ }\bibfield  {title} {\bibinfo {title} {{Electromagnetic diffraction in optical systems. II. Structure of the image field in an aplanatic system}},\ }\href@noop {} {\bibfield  {journal} {\bibinfo  {journal} {Proc. R. Soc. A}\ }\textbf {\bibinfo {volume} {253}},\ \bibinfo {pages} {358} (\bibinfo {year} {1959})}\BibitemShut {NoStop}%
\bibitem [{\citenamefont {T{\"o}r{\"o}k}\ \emph {et~al.}(1995)\citenamefont {T{\"o}r{\"o}k}, \citenamefont {Varga}, \citenamefont {Laczik},\ and\ \citenamefont {Booker}}]{Torok1995}%
  \BibitemOpen
  \bibfield  {author} {\bibinfo {author} {\bibfnamefont {P.}~\bibnamefont {T{\"o}r{\"o}k}}, \bibinfo {author} {\bibfnamefont {P.}~\bibnamefont {Varga}}, \bibinfo {author} {\bibfnamefont {Z.}~\bibnamefont {Laczik}},\ and\ \bibinfo {author} {\bibfnamefont {G.~R.}\ \bibnamefont {Booker}},\ }\bibfield  {title} {\bibinfo {title} {{Electromagnetic diffraction of light focused through a planar interface between materials of mismatched refractive indices: An integral representation}},\ }\href@noop {} {\bibfield  {journal} {\bibinfo  {journal} {J. Opt. Soc. Am. A}\ }\textbf {\bibinfo {volume} {12}},\ \bibinfo {pages} {325} (\bibinfo {year} {1995})}\BibitemShut {NoStop}%
\bibitem [{\citenamefont {Kumar}\ \emph {et~al.}(2022)\citenamefont {Kumar}, \citenamefont {Yatish}, \citenamefont {Gupta}, \citenamefont {Ghosh},\ and\ \citenamefont {Banerjee}}]{Kumar2022Rotational}%
  \BibitemOpen
  \bibfield  {author} {\bibinfo {author} {\bibfnamefont {R.~N.}\ \bibnamefont {Kumar}}, \bibinfo {author} {\bibnamefont {Yatish}}, \bibinfo {author} {\bibfnamefont {S.~D.}\ \bibnamefont {Gupta}}, \bibinfo {author} {\bibfnamefont {N.}~\bibnamefont {Ghosh}},\ and\ \bibinfo {author} {\bibfnamefont {A.}~\bibnamefont {Banerjee}},\ }\bibfield  {title} {\bibinfo {title} {{Probing the rotational spin-Hall effect in a structured Gaussian beam}},\ }\href@noop {} {\bibfield  {journal} {\bibinfo  {journal} {Phys. Rev. A}\ }\textbf {\bibinfo {volume} {105}},\ \bibinfo {pages} {023503} (\bibinfo {year} {2022})}\BibitemShut {NoStop}%
\bibitem [{\citenamefont {Trushkevych}\ \emph {et~al.}(2010)\citenamefont {Trushkevych}, \citenamefont {Xu}, \citenamefont {Lu}, \citenamefont {Zeitler}, \citenamefont {Rungsawang}, \citenamefont {G\"olden}, \citenamefont {Collings},\ and\ \citenamefont {Crossland}}]{Trushkevych2010}%
  \BibitemOpen
  \bibfield  {author} {\bibinfo {author} {\bibfnamefont {O.}~\bibnamefont {Trushkevych}}, \bibinfo {author} {\bibfnamefont {H.}~\bibnamefont {Xu}}, \bibinfo {author} {\bibfnamefont {T.}~\bibnamefont {Lu}}, \bibinfo {author} {\bibfnamefont {J.~A.}\ \bibnamefont {Zeitler}}, \bibinfo {author} {\bibfnamefont {R.}~\bibnamefont {Rungsawang}}, \bibinfo {author} {\bibfnamefont {F.}~\bibnamefont {G\"olden}}, \bibinfo {author} {\bibfnamefont {N.}~\bibnamefont {Collings}},\ and\ \bibinfo {author} {\bibfnamefont {W.~A.}\ \bibnamefont {Crossland}},\ }\bibfield  {title} {\bibinfo {title} {{Broad spectrum measurement of the birefringence of an isothiocyanate based liquid crystal}},\ }\href@noop {} {\bibfield  {journal} {\bibinfo  {journal} {Appl. Opt.}\ }\textbf {\bibinfo {volume} {49}},\ \bibinfo {pages} {5212} (\bibinfo {year} {2010})}\BibitemShut {NoStop}%
\bibitem [{\citenamefont {Li}\ \emph {et~al.}(2005)\citenamefont {Li}, \citenamefont {Wen}, \citenamefont {Gauza}, \citenamefont {Lu},\ and\ \citenamefont {Wu}}]{Li2005}%
  \BibitemOpen
  \bibfield  {author} {\bibinfo {author} {\bibfnamefont {J.}~\bibnamefont {Li}}, \bibinfo {author} {\bibfnamefont {C.-H.}\ \bibnamefont {Wen}}, \bibinfo {author} {\bibfnamefont {S.}~\bibnamefont {Gauza}}, \bibinfo {author} {\bibfnamefont {R.}~\bibnamefont {Lu}},\ and\ \bibinfo {author} {\bibfnamefont {S.-T.}\ \bibnamefont {Wu}},\ }\bibfield  {title} {\bibinfo {title} {{Refractive indices of liquid crystals for display applications}},\ }\href@noop {} {\bibfield  {journal} {\bibinfo  {journal} {J. Disp. Technol.}\ }\textbf {\bibinfo {volume} {1}},\ \bibinfo {pages} {51} (\bibinfo {year} {2005})}\BibitemShut {NoStop}%
\bibitem [{\citenamefont {Alipanah}\ \emph {et~al.}(2022)\citenamefont {Alipanah}, \citenamefont {Zakerhamidi},\ and\ \citenamefont {Ranjkesh}}]{Alipanah2022}%
  \BibitemOpen
  \bibfield  {author} {\bibinfo {author} {\bibfnamefont {Z.}~\bibnamefont {Alipanah}}, \bibinfo {author} {\bibfnamefont {M.~S.}\ \bibnamefont {Zakerhamidi}},\ and\ \bibinfo {author} {\bibfnamefont {A.}~\bibnamefont {Ranjkesh}},\ }\bibfield  {title} {\bibinfo {title} {{Temperature-dependent optical properties of some mixtures nematic liquid crystal}},\ }\href@noop {} {\bibfield  {journal} {\bibinfo  {journal} {Sci. Rep.}\ }\textbf {\bibinfo {volume} {12}},\ \bibinfo {pages} {12676} (\bibinfo {year} {2022})}\BibitemShut {NoStop}%
\end{thebibliography}%
\end{document}